\documentclass[lettersize,journal,twocolumn]{IEEEtran}
\usepackage[utf8]{inputenc}
\usepackage{cite}

\usepackage{amsmath,amssymb,amsfonts}
\usepackage{algorithm}
\usepackage{algcompatible}
\usepackage{algorithmicx}
\usepackage{algpseudocode}
\usepackage{graphicx}
\usepackage{textcomp}
\usepackage{pifont}
\usepackage{mathtools,amssymb, nccmath}
\usepackage{amsthm}
\usepackage{amsmath,amssymb,amsfonts}
\usepackage{xcolor}
\usepackage{xcolor}
\usepackage{graphics}
\usepackage{epsfig}
\usepackage{fancyhdr}
\usepackage{enumitem}
\usepackage{wasysym}
\usepackage{latexsym}
\usepackage{color}
\usepackage{setspace}
\usepackage{cite}
\usepackage[hidelinks]{hyperref}  
\usepackage{mathtools}
\usepackage{mathtools}   

\usepackage{comment}
\usepackage{float}
\usepackage{tikz}
\usepackage{amsmath}
\usetikzlibrary{shapes, arrows.meta, positioning, fit, backgrounds, calc, shadows}

\usepackage{booktabs}
\usepackage[caption=false,labelfont=sf,textfont=sf]{subfig}
\begin{document}
\title{Amalgamated Chirp and OFDM for ISAC: Impairment Analysis and Mitigation}

\author{ Pankaj Kumar,\textit{ Student Member,~IEEE,}  Mohammed~El-Hajjar,\textit{ Senior Member, IEEE,} Ibrahim A.~Hemadeh, \textit{Senior Member, IEEE,} Yasser Mestrah, and Lajos~Hanzo, \textit{ Life Fellow, IEEE} 

\thanks{P. Kumar, M. El-Hajjar, and L. Hanzo are with the School of Electronics and Computer Science, University of Southampton, Southampton SO17 1BJ, U.K. (e-mail:Pankaj.Kumar@soton.ac.uk; meh@ecs.soton.ac.uk; lh@ecs.soton.ac.uk). I. Hemadeh and Y. Mestrah are with InterDigital, EC3A 3DH London, U.K. (e-mail: Ibrahim.Hemadeh@InterDigital.com;
 Yasser.Mestrah@InterDigital.com). }
}

\maketitle
\begin{abstract}
Integrated sensing and communication (ISAC) can be improved by embedding a linear chirp within an orthogonal frequency division multiplexing (OFDM) waveform, where the chirp can be placed on a designated subcarrier for sensing, while other subcarriers carry data. Although this co-design expands the sensing capability, it also imposes practical impairments on the conventional OFDM modulated signals.
This paper examines the practical challenges of combining a linear chirp with OFDM for ISAC, where we focus our attention on two design-specific effects that arise when a chirp is intentionally mapped on the resource elements (REs) of the 5G New Radio (NR) OFDM resource block. Firstly, we define the contamination of the adjacent subcarriers (CAS) as localized interference experienced by the subcarriers next to the chirp subcarrier, rather than spread across the full band. Secondly, we analyze the chirp-rate mismatch (CRM), as the chirp rate difference of the receiver and the transmitter rate; if this is non-zero, it leads to sensing performance degradation. We model CAS and CRM, showing that they are design-induced and parameter-dependent effects of chirp-embedded OFDM. We then design a CAS and CRM-aware receiver that can mitigate these impairments. In our simulations, we vary the receiver bandwidth, chirp amplitude, and CRM to quantify the adjacent-subcarrier interference, communication degradation, and sensing performance loss. The results lead to clear design guidelines for selecting chirp parameters and receiver settings that balance communication reliability with sensing accuracy.
\end{abstract}

\section{Introduction}
Integrated sensing and communication (ISAC) has emerged as a key paradigm for next-generation (NG) wireless systems, enabling a common waveform, spectrum, and hardware platform to support both data delivery and environmental sensing \cite{10418473}. By sharing resources and processing chains, ISAC promises tighter latency budgets, lower cost as well as power, and improved situational awareness for applications such as vehicular networks, robotics, and indoor localization \cite{10328645,11349346}. A central challenge is to design waveforms so that the sensing performance improves without unduly compromising communication reliability, especially under practical receiver constraints and regulatory limits \cite{8869705}.

Within this context, orthogonal frequency-division multiplexing (OFDM) is a natural anchor waveform. In communications, OFDM offers high spectral efficiency and a low-complexity fast Fourier transform (FFT)-based receiver that enables simple per-subcarrier equalization in frequency-selective multipath channels \cite{10664634}. For ISAC, OFDM is equally appealing because its structured time-frequency (TF) grid supports delay-Doppler estimation directly from the received resources, enabling two-dimensional processing that can separate range and Doppler under a standard OFDM-based system
\cite{ 10622269,5776640,11328117}. Wei \emph{et al.}~\cite{9921271} utilized Positioning Reference Signals (PRS) for range-velocity estimation, while subsequent studies~\cite{10561589} jointly leveraged the PRS, Demodulation Reference Signal (DMRS), and Channel State Information Reference Signal (CSI-RS) to create more continuous pilot resources in the time-frequency grid, enabling improved range-Doppler sensing.

The literature has explored multiple ISAC strategies built on OFDM, including embedding sensing pilots\cite{10561589}, allocating dedicated subcarriers for probing \cite{10630588}, and superimposing structured waveforms to enhance target detectability \cite{10255745}. On the other hand, chirp signals are particularly attractive for sensing because of their favorable ambiguity properties and robust matched-filter gain \cite{10554983,7771665,10371091}. Moreover, embedding chirp modulation can reduce the peak-to-average power ratio (PAPR) relative to conventional OFDM signals \cite{9555132}. Prior work has therefore investigated combining chirps with OFDM \cite{8454429, 8782136,6881705}, such as placing chirp components on selected subcarriers or time slots to expose high-resolution range/velocity features, while retaining standard OFDM demodulation for data \cite{9130747,7523229}. In our prior work \cite{11355872}, we proposed an amalgamated chirp-OFDM waveform compatible with the 5G NR resource grid to boost PRS-based sensing. In that initial study we assumed perfect synchronization and the absence of any hardware impairments. {A related but fundamentally different chirp-based waveform is affine frequency division multiplexing (AFDM)~\cite{10087310}, which modulates all data onto an orthogonal chirp basis. By contrast, the waveform of~\cite{11355872} retains the OFDM data subcarriers and maps chirps only onto a few reserved ones, which complies with the standard 5G NR OFDM receiver.}

However, the received signal is inevitably subject to both hardware and synchronization impairments that distort the ideal waveform and introduce interference. In OFDM, the dominant impairments have been richly characterized and widely mitigated in practice. Synchronization errors such as carrier-frequency offset (CFO) \cite{10906061,10806522} impose a complex exponential across the time-domain (TD) samples, yielding a linear phase ramp over the FFT window that breaks subcarrier orthogonality and produces inter-carrier interference (ICI) \cite{10806522,9234389}. 
Sampling-frequency offset (SFO)~\cite{1621415} stems from sampling-clock mismatch, which induces a linearly drifting timing error, likewise inducing ICI. Both CFO/SFO are typically handled via preamble/pilot-aided estimation with tracking and compensation \cite{5441372,9234389}. Additionally, oscillator phase noise is commonly modeled as a per-symbol common-phase error (CPE) plus residual ICI \cite{10746527,deoliveira2024sensingperformanceofdmbasedisac}, and has been mitigated by both pilot-aided and statistical compensation methods \cite{10746527,8010432,10634891,948268}. 
Radio-frequency (RF) front-end impairments further distort the signal:
in-phase/quadrature (I/Q) imbalance couples each subcarrier to its image and it is often mitigated by widely linear calibration \cite{8690669}, while power-amplifier nonlinearity causes spectral regrowth and it is commonly addressed via digital predistortion \cite{10497115}.

Much of the existing literature treats impairments primarily for communications in ISAC systems that use an OFDM waveform, but these effects must also be quantified in terms of sensing metrics~\cite{10684166}. Several recent ISAC studies have investigated how hardware and synchronization impairments impact sensing. Liu \emph{et al.}~\cite{9705498} analyzed sensing-critical impairments ranging from power-amplifier nonlinearity to timing offsets, proposing mitigation strategies such as delayed local oscillator signaling, advanced calibration, and environment-aided processing. Furthermore, Keskin \emph{et al.}~\cite{10102330} demonstrated that the delay-dependent statistics of phase noise can be exploited for resolving range ambiguity, turning a conventional impairment into a sensing aid. Additionally, within the specific domain of OFDM--chirp systems, studies like Li \emph{et al.}~\cite{info15040221} focus primarily on stochastic oscillator phase noise, characterizing it via CPE and ICI components.

Beyond classical RF and synchronization impairments, the embedding of chirps within an OFDM resource grid introduces distinct effects specific to  OFDM--chirp coexistence \cite{info15040221}. Crucially, the interference observed by adjacent data subcarriers is governed not merely by transmit-side spectral leakage but also by the energy required for the receiver’s finite per-subcarrier detection window. However, this receiver-specific coupling is rarely quantified in OFDM–chirp designs, which primarily validate delay–Doppler sensing, while overlooking the associated rate loss on data \cite{Li2018_IETRSN_OFDMChirpCommEmbedded,Lan2019_Sensors_OFDMChirpSubchirp}. Similarly, while ambiguity-optimized OFDM-chirp constructions enhance correlation performance, they typically lack a bandwidth-aware interference model capable of guiding interference-aware chirp placement or characterizing sensitivity to chirp-rate mismatch \cite{Zhao2024_EUSIPCO_HybridOFDMLFM,Zhang2024_JSAC_CrossDomainOFDMDFRC}. Although broader dual-function frameworks confirm system-level feasibility, they generally stop short of translating these insights into practical placement criteria under measurement window constraints, nor do they quantify the degradation arising when the effective received chirp rate deviates from that of transmission \cite{Hu2021_arXiv_LowPAPR_DFRC_MIMOOFDM,10418473}. Even where such mismatches are discussed, the resultant sensing loss is seldom linked to the OFDM receiver’s bandwidth reduction or to the capacity penalty imposed on adjacent subcarriers \cite{deoliveira2024sensingperformanceofdmbasedisac}.
\begin{table*}[!t]
\centering
\tiny
\setlength{\tabcolsep}{1.5pt}
\renewcommand{\arraystretch}{0.2}
\caption{Contrasting our contributions to the existing literature.}
\label{tab:tab_lit_rev_impairments}
\resizebox{\textwidth}{!}{%
\begin{tabular}{|l|c|c|c|c|c|c|c|c|c|c|c|c|c|c|}
\hline
 & \cite{10561589}
 & \cite{9555132}
 & \cite{8454429}
 & \cite{8782136}
 & \cite{6881705}
 & \cite{9130747}
 & \cite{7523229}
 & \cite{11355872}
 & \cite{info15040221}
 & \cite{Li2018_IETRSN_OFDMChirpCommEmbedded}
 & \cite{Lan2019_Sensors_OFDMChirpSubchirp}
 & \cite{Zhao2024_EUSIPCO_HybridOFDMLFM}
 & \cite{Zhang2024_JSAC_CrossDomainOFDMDFRC}
 & Proposed Work \\ 
\hline

Chirp-embedded OFDM
&  & \checkmark &  & \checkmark & \checkmark & \checkmark & \checkmark &  & \checkmark & \checkmark & \checkmark & \checkmark &  & \checkmark \\
\hline

Multipath channel
& \checkmark &  &  & \checkmark &  & \checkmark & \checkmark & \checkmark &  & \checkmark &  &  & \checkmark & \checkmark \\
\hline

Communication performance
&  & \checkmark & \checkmark & \checkmark &  & \checkmark & \checkmark &  & \checkmark & \checkmark &  & \checkmark & \checkmark & \checkmark \\
\hline

Sensing accuracy
& \checkmark &  & \checkmark & \checkmark & \checkmark & \checkmark & \checkmark & \checkmark &  & \checkmark & \checkmark & \checkmark & \checkmark & \checkmark \\
\hline

Multiple chirp components
&  &  &  &  & \checkmark & \checkmark &  &  &  & \checkmark & \checkmark &  &  & \checkmark \\
\hline

\textbf{Chirp placement/spacing rules}
&  &  &  &  &  &  &  &  &  &  & \checkmark &  &  & \checkmark \\
\hline

\textbf{Contamination of adjacent subcarriers}
&  &  &  &  &  &  &  &  &  &  &  &  &  & \checkmark \\
\hline

\textbf{Chirp-rate mismatch}
&  &  &  &  &  &  &  &  &  &  &  &  &  & \checkmark \\
\hline

\textbf{CAS/CRM-aware receiver}
&  &  &  &  &  &  &  &  &  &  &  &  &  & \checkmark \\
\hline

\end{tabular}%
}
\vspace{-2mm}
\end{table*}
Against the above background, this paper builds on this line of work by embedding a linear chirp on a designated OFDM subcarrier alongside data, where we systematically characterize the resultant impairments under a joint communication-sensing framework. These effects are induced by the ISAC waveform design itself and arise from the intentional cohabitation of chirp and OFDM data resources, rather than from conventional synchronization or hardware impairments alone. We study a pair of such impairments. The first is the contamination of adjacent subcarriers (CAS), a deterministic neighbor-subcarrier coupling whose practical impact is set by the receiver's detection window. To address this, we characterize the CAS by deriving a deterministic frequency-domain (FD) interference model and propose a CAS-aware receiver that reconstructs and cancels this chirp-induced interference imposed on the data subcarriers. The second impairment is chirp-rate mismatch (CRM), which occurs when the effective received chirp rate differs from the nominal dechirp rate. This leaves a residual quadratic phase impairment under dechirping, significantly reducing the coherent processing gain. To mitigate this, we present a CRM-aware dechirping refinement that adaptively compensates for the rate mismatch to restore sensing performance. In contrast to classical OFDM impairments that primarily arise from hardware limitations or synchronization errors and often affect the grid broadly, these design-induced effects are localized and tunable through chirp placement, chirp parameters, and receiver settings, enabling explicit trade-offs between communication reliability of the adjacent subcarriers and sensing accuracy. The contributions of this paper are explicitly contrasted to the literature in Table \ref{tab:tab_lit_rev_impairments} and can be summarized as follows:
\begin{itemize}
    \item We formalize a pair of design-induced impairments in chirp-embedded OFDM ISAC, namely the contamination of adjacent subcarriers, which captures  deterministic leakage from chirp-bearing subcarriers (CBSs) into neighboring data subcarriers and CRM.

    \item We characterize CAS by deriving a deterministic FD interference model and by defining metrics that map chirp leakage to interference power and performance loss on data subcarriers.

    \item We provide tolerance-based design rules that map a tolerable communication-performance loss to design parameters, such as how many adjacent subcarriers are affected by the chirp, hence enabling controlled chirp placement within the OFDM grid.
    \item We propose a CAS-aware receiver that reconstructs and cancels chirp-induced interference imposed on affected data subcarriers to mitigate CAS and improve communication performance.
    \item For CRM, we characterize the associated coherent processing-gain loss and propose a CRM-aware dechirping refinement that compensates CRM, restoring coherent integration and improving sensing performance.

    \item We validate the analysis and the proposed methods using Monte Carlo simulations, when CAS and CRM become the main performance limitation, and provide practical guidelines for choosing the OFDM-chirp ISAC parameters.
\end{itemize}
\vspace{-0.2em}
The rest of this paper is organized as follows. In Section \ref{sec:system_model}, we present the OFDM-chirp signal model and state the channel and receiver assumptions. Section \ref{sec:Receiver-Admitted CAS Metrics} defines  CAS metrics and derives tolerance-based rules for selecting the neighbor width and chirp placement. In Section \ref{sec:careceiver}, we develop a CAS-aware receiver based on interference estimation and cancellation applied to the affected data subcarriers. In Section \ref{sec:crm}, we analyze CRM and present a CRM-aware dechirping refinement for sensing. Section \ref{sec:sim_setup} provides simulation results, and Section \ref{sec:conclusion} concludes the paper.
\vspace{-1.0em}
\section{System Model}
\label{sec:system_model}
\begin{figure}[!htb]
\centering
{\includegraphics[width=1.0\linewidth,height=4.5cm,  trim=1pt 1pt 1pt 1pt,clip]{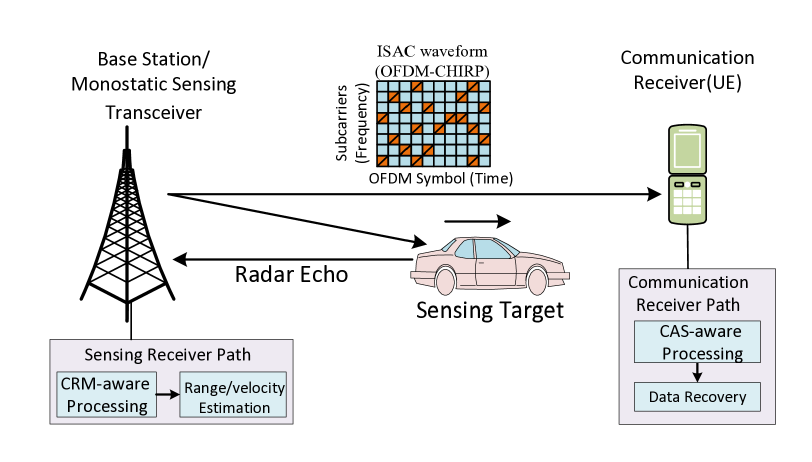}}
\caption{System architecture of the monostatic chirp-embedded OFDM ISAC transceiver, featuring CAS-aware data recovery and CRM-aware sensing refinement.}
\label{fig:system_model}
\end{figure}
Fig.~\ref{fig:system_model} shows the system model, which employs a chirp-based OFDM transceiver, where linear chirps are superimposed onto designated subcarriers within the standard TF resource grid, while the remaining subcarriers are reserved for data transmission. To address the distinct co-design impairments introduced by this amalgamated waveform, the receiver architecture is partitioned into dedicated communication and sensing branches. At the user equipment (UE) of Fig.~\ref{fig:system_model}, the communication path incorporates a CAS-aware processing unit that reconstructs and cancels the deterministic spectral leakage originating from the chirp-bearing subcarrier (CBS) into adjacent data subcarriers prior to data recovery. In parallel, the monostatic radar transceiver at the base station processes the radar echo reflected by the sensing target of Fig.~\ref{fig:system_model} through a sensing receiver path. The sensing branch incorporates a CRM refinement stage that adaptively estimates the effective received chirp rate. This reduces dechirping loss and improves the coherent processing gain required for accurate range and velocity estimation. 
Since the CRM-refined CAS-aware receiver uses the chirp-rate estimate from the sensing branch, it is intended for monostatic or shared local oscillator (LO) transceivers \cite{8076906}, where this information can be shared.
\begin{figure*}[t]
    \centering
    \resizebox{1.0\textwidth}{!}{%
    \begin{tikzpicture}[
        font=\huge,
        block/.style = {draw, rectangle, fill=white,
                        minimum height=3.5em, minimum width=8.5em,
                        align=center, drop shadow, font=\huge},
        sum/.style   = {draw, circle, inner sep=0pt, minimum size=8.5mm},
        input/.style = {coordinate},
        line/.style  = {draw, -{Latex[length=4.2mm]}, thick},
        groupbox/.style = {draw=teal!80, dashed, inner sep=15pt, rounded corners, fill=cyan!4},
        rxbox/.style    = {draw=teal!80, dashed, inner sep=28pt, rounded corners, fill=cyan!4},
        commbox/.style  = {draw=red!60, solid, inner sep=12pt, rounded corners, fill=red!5},
        sensbox/.style  = {draw=blue!60, solid, inner sep=12pt, rounded corners, fill=blue!5},
        labelsmall/.style = {font=\huge}
    ]

    \def\colsep{1.35cm}        
    \def\rowsep{4.0cm}         
    \def\splitsep{1.35cm}      
    \def\kdatasep{2.25cm}      

    \def\sensdrop{-0.7cm}      

    \node[input] (data_in) {};

    \node[block, right=1.6cm of data_in] (qam) {QAM\\Modulation};
    \node[block, right=1.15cm of qam, fill=blue!5] (mapper) {Map to\\$\mathcal{K}_{\text{data}}$};
    
    \node[block, right=2.5cm of mapper] (idft) {IDFT\\(data on $\mathcal{K}_{\text{data}}$)};

    \node[sum, right=2.95cm of idft] (tx_sum) {$\oplus$};
    \node[block, right=1.35cm of tx_sum] (cp) {Add CP};
    \node[coordinate, right=1.2cm of cp] (tx_out) {};

    \node[block, below=3.35cm of tx_sum] (weightA) {Amplitude\\$\times A_{k_c}$};
    \node[block, left=1.15cm of weightA] (shiftkc) {Subcarrier shift\\$\times e^{j2\pi k_c n/N}$};
    \node[block, left=1.15cm of shiftkc] (chirp_gen) {Chirp kernel\\$c_{k_c}[n]$};

    \draw[line] (data_in) --
        node[pos=0.35, above, labelsmall, yshift=10pt] (bits_lbl) {Bits}
        (qam);

    \draw[line] (qam) -- (mapper);
    
    \draw[line] (mapper) -- 
        node[midway, above, labelsmall, yshift=10pt] {$X[k]$}
        (idft);

    \draw[line] (idft) --
        node[midway, above, labelsmall, yshift=10pt] (xdata_lbl) {$x_{\text{data}}[n]$}
        (tx_sum);

    \draw[line] (chirp_gen) -- (shiftkc);
    \draw[line] (shiftkc) -- (weightA);
    \draw[line, shorten <=2pt, shorten >=2pt] (weightA.north) --
        node[right, pos=0.30, labelsmall] (cbs_lbl) {CBS term}
        (tx_sum.south);

    \draw[line] (tx_sum) -- node[above,labelsmall]{$x[n]$} (cp);
    \draw[line] (cp) -- (tx_out);

    \node[block, right=1.7cm of tx_out, fill=yellow!10] (channel) {Multipath\\Channel $h[\ell]$};
    \node[sum, right=1.15cm of channel] (noise_sum) {$+$};
    \node[above=0.95cm of noise_sum, font=\huge] (n_in) {$v[n]$};

    \draw[line] (tx_out) -- (channel);
    \draw[line] (channel) -- (noise_sum);
    \draw[line] (n_in) -- (noise_sum);

    \node[block, right=1.35cm of noise_sum] (rxfft) {CP Removal\\+ FFT};

    \node[block, right=\splitsep of rxfft, fill=blue!5] (split)
        {Subcarrier\\Partition\\$\{\mathcal{K}_{\text{chirp}},\mathcal{K}_{\text{data}}\}$};

    \draw[line] (noise_sum) -- (rxfft);
    \draw[line] (rxfft) -- (split);

    \node[block, right=\kdatasep of split, fill=red!5] (crm_rx)
        {CAS-aware\\Receiver\\(Cancel + EQ)};

    \node[block, right=\colsep of crm_rx] (qam_demap) {QAM\\Demap};
    \node[block, right=\colsep of qam_demap] (sink) {Data};

    \draw[line] (split.east) -- node[above,labelsmall]{$\mathcal{K}_{\text{data}}$} (crm_rx.west);
    \draw[line] (crm_rx) -- (qam_demap);
    \draw[line] (qam_demap) -- (sink);

    \def\sensxshift{-0.0cm}

    \node[block, below=\rowsep of split, yshift=\sensdrop, xshift=\sensxshift, fill=blue!5]
        (dechirp) {Dechirp\\(nominal $\mu$)};

    \node[block, right=\colsep of dechirp, fill=blue!5]
        (crm_ref) {CRM refinement\\estimate $\hat{\mu}$};

    \node[block, right=\colsep of crm_ref]
        (est) {Range/Vel\\Est};

    \draw[line] (split.south) -- node[left, labelsmall]{$\mathcal{K}_{\text{chirp}}$} (dechirp.north);
    \draw[line] (dechirp) -- (crm_ref);
    \draw[line] (crm_ref) -- (est);

    \node[below=0.35cm of crm_ref, red, align=center, font=\LARGE]
        (crm_text) {\textbf{CRM:} $\mu_{\text{rx}}\neq \mu_{\text{tx}}$};

    \def\txTopPad{1.4cm}      
    \def\txBottomPad{3.0cm}   

    \coordinate (tx_pad_left)  at ($(data_in) + (0.9cm,0)$);
    \coordinate (tx_pad_right) at ($(cp.east) + (0.1cm,0)$);
    \coordinate (tx_pad_top) at ($(qam.north) + (0,\txTopPad)$);
    \coordinate (tx_pad_bot) at ($(weightA.south) + (0,-\txBottomPad)$);

    \coordinate (rx_pad_top) at ($(crm_rx.north) + (0,0.5cm)$);
    \coordinate (rx_pad_bot) at ($(crm_text.south) + (0,-0.5cm)$);

    \begin{scope}[on background layer]
      \node[groupbox,
            fit=(data_in) (qam) (mapper) (idft) (tx_sum) (cp)
                (chirp_gen) (shiftkc) (weightA)
                (bits_lbl) (xdata_lbl) (cbs_lbl)
                (tx_pad_left) (tx_pad_right) (tx_pad_top) (tx_pad_bot)
            ] {};

      \node[rxbox,
            fit=(rxfft) (split)
                (crm_rx) (qam_demap) (sink)
                (dechirp) (crm_ref) (est) (crm_text)
                (rx_pad_top) (rx_pad_bot)
            ] {};

      \node[commbox,
            fit=(crm_rx) (qam_demap) (sink)
            ] {};

      \node[sensbox,
            fit=(dechirp) (crm_ref) (est) (crm_text)
            ] {};
    \end{scope}

    \end{tikzpicture}
    }%

    \caption{System block diagram of the chirp-embedded OFDM ISAC transceiver, featuring receiver-side CAS-aware cancellation for data and CRM-aware dechirping refinement for sensing.}
    \label{fig:system_diagram}
\end{figure*}
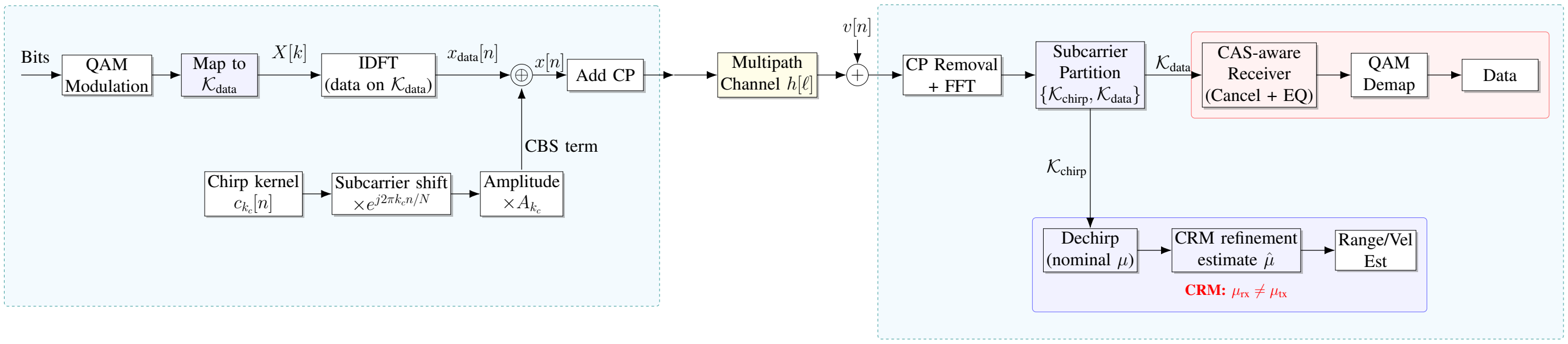

The transceiver architecture of the proposed chirp-based OFDM ISAC system is depicted in Fig.~\ref{fig:system_diagram}. At the transmitter, the communication data stream undergoes quadrature amplitude modulation (QAM) and is mapped to dedicated data subcarriers before being transformed to the TD via an inverse discrete Fourier transform (IDFT). Concurrently, discrete linear chirp sequences are generated, shifted to designated CBSs, scaled by complex amplitude, and superimposed onto the TD OFDM symbol before cyclic prefix (CP) insertion, as shown in Fig.~\ref{fig:system_diagram}. After propagating through a multipath channel, the received signal undergoes CP removal and FFT processing. At this stage, as illustrated in Fig.~\ref{fig:system_diagram}, the received signal may be processed through the communication path, the sensing path, or both, depending on whether the objective is data recovery, target parameter estimation, or joint operation. 

In practice, the received signal is also affected by several impairments that influence both communication reliability and sensing accuracy. To address the resultant co-design impairments, the receiver architecture is partitioned into communication and sensing branches. The communication path incorporates a CAS-aware processing unit that extracts the data subcarriers and applies a cancellation and equalization stage to mitigate deterministic chirp leakage before data recovery, as shown in Fig.~\ref{fig:system_diagram}. In parallel, the sensing path extracts the CBS, performs dechirping, and implements a CRM refinement stage that adaptively estimates the effective received chirp rate to compensate for rate mismatches. This improves the coherent processing gain for range and velocity estimation. We next define the discrete OFDM grid and subcarrier partitioning strategy, followed by the formulation of the TD transmit signal with multi-chirp mapping. Hence, we establish the multipath channel characteristics and the resultant received signal model.

We consider a baseband OFDM signal having \(N\) subcarriers, using a sampling interval of \(T_s\), symbol time \(T=NT_s\), and cyclic prefix (CP) of length $N_{cp}$. The subcarrier spacing is $\Delta f = 1/T$.
Let the time and frequency indices be denoted by $n\in\{0,...,N-1\}$ and $k\in\{0,...,N-1\}$, respectively. The corresponding IDFT and discrete Fourier transform (DFT) pair is given by
\begin{equation}\label{eq:idft}
x_{data}[n] = \frac{1}{\sqrt{N}}\sum_{k=0}^{N-1} X[k]\;e^{\mathrm{j}\frac{2\pi kn}{N}},
\end{equation}

\begin{equation}\label{eq:dft}
X[k] = \frac{1}{\sqrt{N}}\sum_{n=0}^{N-1} x_{data}[n]\;e^{-\mathrm{j}\frac{2\pi kn}{N}}.
\end{equation}

Let $\mathcal{K}_{act}\subseteq\{0,...,N-1\}$ represent the set of active subcarriers for the OFDM symbol under study. We partition this active set into data and CBS, so that:
\begin{equation}\label{eq:K_partition}
\begin{aligned}
\mathcal{K}_{\mathrm{act}}
&= \mathcal{K}_{\mathrm{data}} \,\cup\, \mathcal{K}_{\mathrm{chirp}},\qquad
\mathcal{K}_{\mathrm{data}} \cap \mathcal{K}_{\mathrm{chirp}}
&= \varnothing,
\end{aligned}
\end{equation}
where $\mathcal{K}_{\mathrm{data}}$ represents the set of subcarrier indices allocated to communication data symbols and $\mathcal{K}_{\mathrm{chirp}}$ represents the set of CBSs. The CBSs are placed at regular subcarrier intervals, as shown in Fig. \ref{fig:overlapping}. To specify their locations, let \(k_{\mathrm{ref}} \in \{0,\ldots,N-1\}\) denote a reference subcarrier that serves as the starting index for the CBS placement pattern. Let $Q$ denote the minimum spacing (in subcarriers) between any two CBSs and 
\(Q_c\) represent the total number of CBSs embedded within the OFDM symbol. We choose an integer spacing of $Q\ge1$  and a total count of $Q_{c}\ge1$ to specify how many CBSs are utilized within the OFDM symbol. Using the integer enumerator $q\in\{0,1,...,Q_{c}-1\}$ , the subcarrier sets are defined as:
\begin{equation}
\begin{aligned}
\mathcal{K}_{\mathrm{chirp}}
&= \bigl\{\, k_{\mathrm{ref}} + q\,Q \;(\bmod \hspace{0.3em} N) \;:\; q=0,1,\ldots,Q_c{-}1 \,\bigr\},\\
\mathcal{K}_{\mathrm{data}}
&= \mathcal{K}_{\mathrm{act}} \setminus \mathcal{K}_{\mathrm{chirp}}.\label{eq:k_chirp_q}
\end{aligned}
\end{equation}

All subcarrier indices are computed modulo \(N\) on the \(N\)-point FFT grid, so the construction remains within \(\{0,\ldots,N-1\}\). 
 The spacing parameter \(Q\) enforces a constant separation of \(Q\) subcarriers between consecutive elements of \(\mathcal{K}_{\mathrm{chirp}}\) (regular placement), while the cardinality satisfies \(|\mathcal{K}_{\mathrm{chirp}}|=Q_c\). When analyzing a single CBS, we denote it as $k_c \in \mathcal{K}_{chirp}$. When aggregating or summing over all CBS, $k_c$ serves as the index. 
Finally, for subsequent interference analysis, the spectral distance from a focused chirp subcarrier to any observation subcarrier $k$ is written as the centered subcarrier offset $\Delta=\langle k-k_{c}\rangle_{N}$.
\vspace{-1.2em}
\subsection{Transmit Signal with Multi-Chirp Mapping}
As illustrated in Fig.~\ref{fig:system_diagram}, the communication bits are first QAM modulated and mapped onto the data-subcarrier set \(\mathcal{K}_{\mathrm{data}}\). The resultant FD symbols \(X[k]\) are then transformed through the IDFT block to generate the conventional TD OFDM data component, denoted by \(x_{\mathrm{data}}[n]\).
In parallel, the sensing branch in Fig.~\ref{fig:system_diagram} generates the chirp-bearing component. Specifically, a discrete chirp kernel is formed, shifted to the designated CBSs in \(\mathcal{K}_{\mathrm{chirp}}\), and weighted by the corresponding complex amplitudes. This produces the CBS term, which is superimposed onto the OFDM data waveform to obtain the composite TD transmit signal prior to CP addition, given by
\begin{equation}
x[n]
=
\frac{1}{\sqrt{N}}\!\!\sum_{k\in\mathcal{K}_{\mathrm{data}}}\!\! X[k]\,e^{\mathrm{j}\frac{2\pi kn}{N}}
\;+\;
\sum_{k_c\in\mathcal{K}_{\mathrm{chirp}}}\! A_{k_c}\,e^{\mathrm{j}\frac{2\pi k_c n}{N}}\,c_{k_c}[n],
\label{eq:tx_multi_chirp}
\end{equation}
where the discrete chirp kernel associated with subcarrier $k_c$ is defined by a quadratic phase modulation:
\begin{equation}
c_{k_c}[n]
=
\exp\!\Big(\mathrm{j}\pi\,\mu\big(\tfrac{n}{N}\big)^{2}\Big),
\qquad n=0,\ldots,N-1,
\label{eq:discrete_chirp_kernel}
\end{equation}
where \(A_{k_c}\in\mathbb{C}\) sets the per-subcarrier complex amplitude/phase and \(\mu\in\mathbb{R}\) is a normalized chirp-rate parameter. Note that \(|c_{k_c}[n]|=1\) for all \(n\). 
Although the chirp is nominally mapped to a designated CBS, it is not
necessarily limited to one subcarrier spacing. The normalized chirp-rate
parameter \(\mu\) controls how much bandwidth the chirp occupies relative to
the OFDM subcarrier spacing, with
\(B_{\mathrm{chirp}}\approx |\mu|\Delta f\). Therefore, depending on the
chosen value of \(\mu\), the chirp may occupy approximately one subcarrier
spacing or extend over several subcarrier spacings. Only the CBSs in
\eqref{eq:k_chirp_q} are reserved for sensing; the chirp energy spreading onto
the neighboring data subcarriers constitutes the CAS, which is captured exactly
by the leakage kernel in \eqref{eq:lambda} for any \(\mu\).
 After symbol generation, a cyclic prefix (CP) of length \(N_{\mathrm{cp}}\) is appended as shown in Fig.~\ref{fig:system_diagram}.
\vspace{-1.0em}
\subsection{Received Signal and Contamination Model}
We consider a multipath propagation channel with discrete-time impulse response \(h[\ell]\), where \(\ell=0,\ldots,L-1\) and \(L\) denotes the channel length. The received signal is further affected by additive white Gaussian noise (AWGN) \(v[n]\sim\mathcal{CN}(0,N_0)\), where \(N_0\) denotes the noise variance. It is also subject to oscillator phase noise \(\phi[n]\) and a normalized CFO \(\epsilon\), where \(\epsilon\) is normalized to the subcarrier spacing. After CP removal, the received TD signal can be written as
\begin{equation}
y[n]=e^{\mathrm{j}\phi[n]}e^{\mathrm{j}\frac{2\pi\epsilon n}{N}}\sum_{\ell=0}^{L-1}h[\ell]\,x[n-\ell]+v[n],
\label{eq:phi_n}
\end{equation}
where \(x[n]\) denotes the transmitted composite TD signal, \(y[n]\) is the received signal after CP removal, and \(N\) is the FFT size. At the receiver, an \(N\)-point FFT is applied to transform the received signal back to the frequency domain. As shown in Fig.~\ref{fig:system_diagram}, the post-FFT signal may be directed to either the communication branch, the sensing branch, or both, depending on the receiver objective. In the communication branch, the subcarriers in \(\mathcal{K}_{\mathrm{data}}\) are used for data recovery through channel estimation and symbol demapping, whereas in the sensing branch, the chirp-bearing subcarriers in \(\mathcal{K}_{\mathrm{chirp}}\) are processed for target-parameter estimation. In the following, we focus our attention on the communication receiver, where the chirp-bearing sensing components may interfere with neighboring data subcarriers after FFT demodulation.

\begin{figure*}[!htb]
\centering
{\includegraphics[width=1.0\linewidth,height=3.5cm,  trim=15pt 15pt 15pt 15pt,clip]{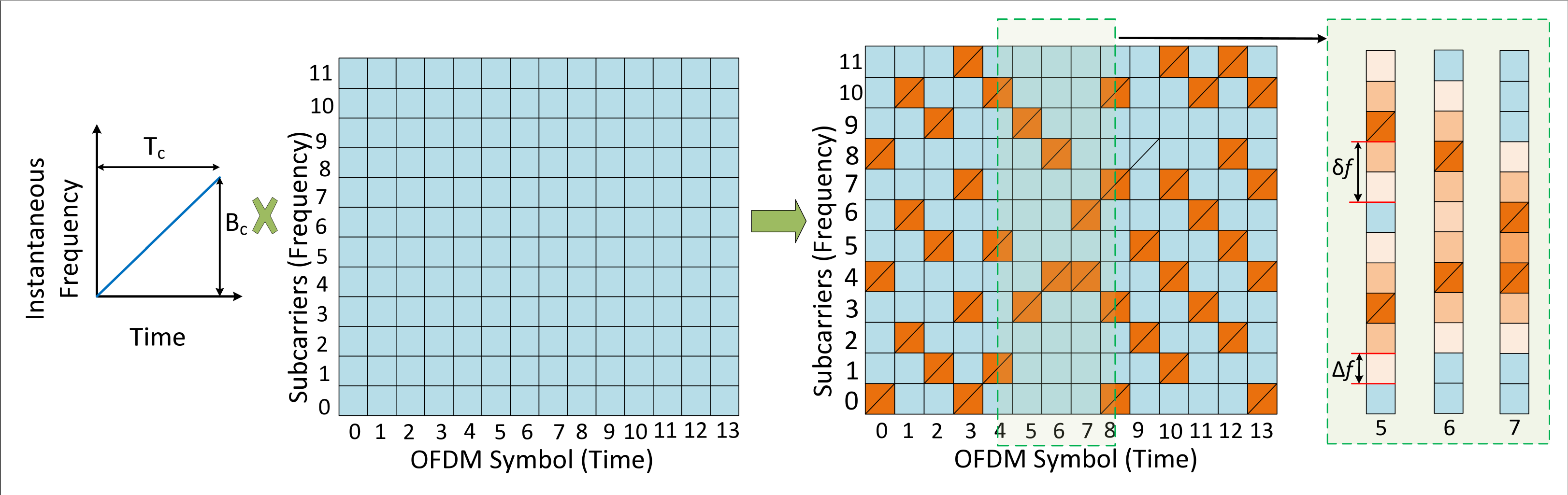}}
\caption{Embedding a chirp into an OFDM resource block by mapping it onto CBSs (orange REs). The zoomed view illustrates the neighborhood of single-sided extent $\delta f=m\Delta f$ around each CBS, which governs contamination of adjacent subcarriers and possible overlap between affected sets.}
\label{fig:overlapping}
\end{figure*}

As illustrated in Fig.~\ref{fig:overlapping}, which depicts the embedding of chirps within a standard 5G NR resource block (RB), the quadratic phase structure of the chirp waveform causes energy spreading into the neighboring FFT bins after demodulation. This receiver-domain effect, which is quantified in the following subsection, contaminates the adjacent communication subcarriers and it is therefore referred to as CAS. 

The following FD model is obtained under the standard OFDM circular-convolution
condition, namely that the CP length is not shorter than the channel memory
\((L-1\leq N_{\mathrm{cp}})\), the FFT window is correctly aligned, and the
channel is quasi-static over one OFDM symbol. Under these assumptions, the
CP-extended chirp component undergoes circular convolution with the multipath
channel. Hence, the FFT-domain contribution of the chirp centered at \(k_c\)
satisfies
\begin{equation}
\begin{aligned}
&\frac{1}{\sqrt{N}}
\sum_{n=0}^{N-1}\sum_{\ell=0}^{L-1}
h[\ell]\,
e^{\mathrm{j}\frac{2\pi k_c (n-\ell)_N}{N}}\,
c_{k_c}[(n-\ell)_N]\,
e^{-\mathrm{j}\frac{2\pi kn}{N}}  \\
&\hspace{2.5cm}
= H[k]\Lambda_{k\leftarrow k_c},
\end{aligned}
\end{equation}
where \((\cdot)_N\) denotes modulo-\(N\) indexing. Therefore, after OFDM
demodulation, the signal received on subcarrier \(k\) can be expressed as
\begin{equation}
Y[k]
= H[k]\!\left(
X[k]+\sum_{k_c\in\mathcal{K}_{\mathrm{chirp}}}
A_{k_c}\Lambda_{k\leftarrow k_c}
\right)+V[k],
\label{eq:yk_model}
\end{equation}
where \(H[k]\) is the channel's frequency response modeled as
\begin{equation}
H[k]=\sum_{\ell=0}^{L-1} h[\ell] e^{-j\frac{2\pi k}{N}\ell},
\qquad k=0,\ldots,N-1,
\label{eq:Hk_def}
\end{equation}
while \(V[k]\) denotes the DFT of \(v[n]\). 
If the CP is insufficient, the FFT window is misaligned, or the channel varies
within one OFDM symbol, the chirp leakage becomes channel-coupled and the
simplified diagonal form in \eqref{eq:yk_model} no longer applies.
The chirp-induced interference that forms the basis of the CAS analysis is shown in \eqref{eq:yk_model}.
In this treatise, conventional OFDM synchronization impairments are assumed to be
estimated and compensated before the proposed CAS/CRM processing. In particular,
CFO and SFO can be handled using standard preamble- or pilot-aided estimation
and tracking methods~\cite{5441372,9234389}, while oscillator phase noise can
be mitigated using pilot-aided or statistical compensation techniques
~\cite{10746527,8010432,10634891,948268}. Phase-noise estimation and
compensation methods have also been reported for OFDM--chirp systems, such as those in
~\cite{info15040221}. Under this standard pre-compensation assumption, the
subsequent analysis focuses on the design-induced impairments caused by the
intentional amalgamation of chirp and OFDM, namely CAS and CRM.
The deterministic chirp-induced leakage kernel represents the spectral footprint from the CBS $k_c$ into the subcarrier $k$, and can be defined as:
\begin{equation}
\Lambda_{k\leftarrow k_c}= \frac{1}{\sqrt{N}}\sum_{n=0}^{N-1} c_{k_c}[n]\,e^{-j 2\pi (k-k_c)n/N}.
\label{eq:lambda}
\end{equation}
 For fixed \(k_c\), the leakage kernel \(\Lambda_{k \leftarrow k_c}\) denotes the deterministic FD response induced by the CBS at \(k_c\) on subcarrier \(k\). If a TD windowing function $w[n]$ is applied at the receiver prior to the FFT (where $w[n]\equiv1$ corresponds to the standard rectangular window), the generalized leakage kernel becomes:

\begin{equation}
\Lambda^{(w)}_{k\leftarrow k_c}
=
\frac{1}{\sqrt{N}}
\sum_{n=0}^{N-1}
w[n]\,
\exp\!\Big(\mathrm{j}\pi\mu(n/N)^2\Big)\,
e^{-\mathrm{j}\frac{2\pi (k-k_c)n}{N}}.
\label{eq:lambda_windowed}
\end{equation}

The generalized kernel in \eqref{eq:lambda_windowed} shows that CAS is the DFT
coefficient of the windowed chirp sequence \(w[n]c_{k_c}[n]\) evaluated at the
offset \(k-k_c\). Hence, CAS is a deterministic, design-induced form of
windowed spectral leakage/ICI. A non-rectangular receiver window, such as a Hann
or Blackman window, changes the main-lobe and sidelobe structure of
\(\Lambda^{(w)}_{k\leftarrow k_c}\), and therefore changes the severity and
spatial extent of CAS. In contrast to CFO- or phase-noise-induced ICI, CAS is caused by
the intentionally inserted CBS and it is controllable through the chirp rate,
chirp amplitude, CBS placement, and receiver window.
To describe the relative position of subcarrier \(k\) with respect to the CBS \(k_c\), we define the subcarrier offset relative to \(k_c\) as
\begin{equation}
\Delta=\langle k-k_c\rangle_N \in \left\{-\lfloor N/2\rfloor,\ldots,\lceil N/2\rceil-1\right\},
\label{eq:offset}
\end{equation}
where \(\langle\cdot\rangle_N\) denotes the modulo-\(N\) operation.
This allows us to express the leakage kernel compactly in its offset-domain representation as follows:
\begin{equation}
\Lambda_{k\leftarrow k_c} = \Lambda\!\big(\langle k-k_c\rangle_N\big)=\Lambda(\Delta),
\end{equation}
with
\begin{equation}
\Lambda(\Delta) = \frac{1}{\sqrt{N}}\sum_{n=0}^{N-1} c_{k_c}[n]\,e^{-j2\pi \Delta n/N}.
\end{equation}
In the next section, we mathematically formalize these affected neighbor sets and derive the interference power accumulated within these regions.
\section{CAS Metrics}\label{sec:Receiver-Admitted CAS Metrics}
In this section, we quantify CAS by defining the affected neighbor set and evaluating the chirp-leakage power accumulated over that region. Building on the deterministic leakage kernel $\Lambda_{k\leftarrow k_c}$ derived in Section II, we first express CAS in subcarrier-index form and then extend the formulation to multiple CBS placements. This extension explicitly captures how the spacing among CBSs and the overlap among their affected neighborhoods influence the total contamination experienced by the communication receiver. We use these accumulated-power results together with signal-to-interference-plus-noise ratio (SINR)-based criteria to guide the design of the evaluated interference region and the minimum CBS separation.
\vspace{-1.0em}
\subsection{Affected Subcarrier Sets and Contamination Power}
Since chirp leakage spreads to both sides of the CBS, the affected neighborhood is conveniently described by its single-sided extent. Let $m$ denote the number of adjacent subcarriers affected on one side of the CBS. As illustrated in Fig.~\ref{fig:overlapping}, this parameter is intentionally selected to capture only the immediate spectral vicinity of the chirp, where CAS remains significant. Subcarriers located beyond this distance experience negligible deterministic leakage and can be reliably decoded without explicit CAS mitigation. In the example shown in Fig.~\ref{fig:overlapping}, $m$ is set to 2, which means that the chirp affects two adjacent subcarriers on each side of the CBS. For a given CBS $k_c$, we define the affected subcarrier set as the set of neighboring subcarriers excluding the CBS itself, which we denote by
\begin{equation}
\mathcal{B}(k_c,m)
= \Big\{\,k\in\{0,\ldots,N-1\}: 1\leq \big|\langle k-k_c\rangle_N\big|\leq m\,\Big\}.
\label{eq:slices1}
\end{equation}
If $k_c$ is located at least $m$ subcarriers away from the subcarrier-grid boundaries, the circular modulo wrap-around effect becomes negligible, and the formulation simplifies to the contiguous symmetric set as
\(
\mathcal{B}(k_c,m)=\{k_c-m,\ldots,k_c-1,\;k_c+1,\ldots,k_c+m\}.
\)
Let the complete set of CBSs be denoted by $\mathcal{K}_{\mathrm{chirp}}=\{k_{c,q}\}_{q=0}^{Q_c-1}$. For each index $q$, we define the individual affected subcarrier set as $\mathcal{B}_q=\mathcal{B}(k_{c,q},m)$. For scenarios involving multiple CBSs, the total affected subcarrier space evaluated by the receiver is defined by 
\begin{equation}
\mathcal{U}_m=\bigcup_{q=0}^{Q_c-1}\mathcal{B}_q,
\label{eq:Um_def_contam}
\end{equation}
where the single-sided frequency extent around each chirp corresponds to $\delta f=m\Delta f$, as shown in Fig.~\ref{fig:overlapping}.
Consider first a single CBS at $k_c$ with complex amplitude $A_{k_c}$. The contamination power accumulated over its affected set is
\begin{align}
\varepsilon(m)
&=\sum_{k\in\mathcal{B}(k_c,m)}
 \bigl| A_{k_c}\Lambda_{k\leftarrow k_c}\bigr|^{2}
=\lvert A_{k_c}\rvert^{2}
\sum_{k\in\mathcal{B}(k_c,m)}
   \bigl|\Lambda_{k\leftarrow k_c}\bigr|^{2}.
\label{eq:eps_sym_single}
\end{align}
Next, consider two CBSs at $k_{c,1}$ and $k_{c,2}$ with corresponding complex amplitudes $A_1=A_{k_{c,1}}$ and $A_2=A_{k_{c,2}}$. Let $\mathcal{B}_{1}=\mathcal{B}(k_{c,1},m)$ and $\mathcal{B}_{2}=\mathcal{B}(k_{c,2},m)$ denote their respective affected sets. The contamination power accumulated by each CBS over its individual affected set is formulated as:
\begin{equation}
\varepsilon_1(m)=|A_1|^{2}\sum_{k\in \mathcal{B}_1}\big|\Lambda_{k\leftarrow k_{c,1}}\big|^{2},
\label{eq:eps1_two}
\end{equation}
\begin{equation}
\varepsilon_2(m)=|A_2|^{2}\sum_{k\in \mathcal{B}_2}\big|\Lambda_{k\leftarrow k_{c,2}}\big|^{2}.
\label{eq:eps2_two}
\end{equation}
To construct a total interference metric, while evaluating each affected
subcarrier only once, we define the pairwise union
\(\mathcal{U}_{m}=\mathcal{B}_{1}\cup\mathcal{B}_{2}\). Since the two chirp
components are deterministic, their leakage contributions on a shared
subcarrier must be accumulated coherently before computing the power. Hence, we have
\begin{equation}
\varepsilon_{\mathrm{tot}}(m)
=
\sum_{k\in \mathcal{U}_m}
\left|
A_1\Lambda_{k\leftarrow k_{c,1}}
+
A_2\Lambda_{k\leftarrow k_{c,2}}
\right|^{2}.
\label{eq:eps_tot_two}
\end{equation}
Expanding \eqref{eq:eps_tot_two} gives the individual leakage powers and the
coherent cross term
\(2\Re\{A_1A_2^{*}\Lambda_{k\leftarrow k_{c,1}}
\Lambda_{k\leftarrow k_{c,2}}^{*}\}\), which captures constructive or
destructive summation on shared affected subcarriers.
If the subcarrier sets are strictly disjoint
\((\mathcal{B}_{1}\cap\mathcal{B}_{2}=\emptyset)\), the total evaluated
bandwidth spans \(|\mathcal{U}_{m}|=4m\) subcarriers. Under the
threshold-truncated affected-set model, each evaluated subcarrier is then
dominated by one CBS contribution, so the total contamination reduces to the
sum of the corresponding individual powers. Conversely, if the affected sets
overlap, the union size is reduced to
\begin{equation}
|\mathcal{U}_m| = 4m - O,\quad \text{where}\quad
O = |\mathcal{B}_1\cap \mathcal{B}_2| \in \{1,\ldots,2m-1\}.
\label{eq:overlap_two}
\end{equation}
Within this intersection, the overlapped subcarriers are contaminated by simultaneous
leakage from both CBSs, and these contributions combine coherently according
to \eqref{eq:eps_tot_two}.
As illustrated in Fig.~\ref{fig:overlapping}, mapping a chirp onto a CBS does not confine all of its energy to a single resource element after OFDM demodulation; instead, part of the chirp energy leaks into adjacent subcarriers within the same OFDM symbol. The gradually lighter shading in Fig.~\ref{fig:overlapping} indicates that this deterministic leakage decays as the subcarrier index moves farther away from the CBS. OFDM Symbols 5--7 in Fig.~\ref{fig:overlapping} qualitatively illustrate how the relative placement of two CBSs gives rise to three affected-set interaction cases: non-overlapping, overlap-recoverable, and overlap-outage. To analyze this mathematically, consider $m=2$, which means that the leakage from a CBS is evaluated over two adjacent subcarriers on each side of the CBS. Thus, a single CBS affects four adjacent subcarriers in total, as shown in Fig.~\ref{fig:overlapping}. In OFDM Symbol 5, the two CBSs are spaced sufficiently far apart, hence their affected sets do not overlap, i.e. $O=0$. Therefore, the two CBSs together result in 8 distinct affected subcarriers. By contrast, OFDM Symbols 6 and 7 correspond to closer CBS placements for which the affected neighborhoods intersect. For example, if $k_{c,1}=4$ and $k_{c,2}=7$, the corresponding affected sets become $\mathcal{B}_1=\{2,3,5,6\}$ and $\mathcal{B}_2=\{5,6,8,9\}$, so the overlap occurs explicitly on subcarriers 5 and 6, yielding $O=|\mathcal{B}_1\cap\mathcal{B}_2|=2$ and $|\mathcal{U}_m|=4m-O=6$. In Fig.~\ref{fig:overlapping}, Symbol 6 represents the overlap-recoverable case, where the aggregate contamination over these shared subcarriers remains below the threshold $J_{\mathrm{th}}$, which is defined later. By contrast, Symbol 7 represents the overlap-outage case, where stronger summation over the same shared subcarriers causes the accumulated contamination to exceed $J_{\mathrm{dec}}$. 

Finally, we generalize this framework to $Q_c$ CBSs with indices 
$\mathcal{K}_{chirp}=\{k_{c,0},...,k_{c,Q_{c}-1}\}$ and corresponding amplitudes 
$\{A_{q}\}_{q=0}^{Q_{c}-1}$, where $A_q = A_{k_{c,q}}$. For a given width $m$, 
the affected set around each CBS is $\mathcal{B}_q = \mathcal{B}(k_{c,q}, m)$, 
and the total affected subcarrier space $\mathcal{U}_m$ is defined as in 
\eqref{eq:Um_def_contam}. The contamination attributable to chirp $q$ over its 
own affected set is evaluated as the individual contamination power:
\begin{equation}
\varepsilon_q(m) \;=\; |A_q|^{2} \sum_{k\in \mathcal{B}_q} 
\big|\Lambda_{k\leftarrow k_{c,q}}\big|^{2},
\qquad q=0,\ldots,Q_c-1.
\label{eq:mc_perchirp}
\end{equation}
For an arbitrary affected subcarrier set
\(\mathcal{B}\subseteq\{0,\ldots,N-1\}\), the total contamination must also
be formed coherently, when several CBSs contribute to the same subcarrier.
Therefore, the total contamination power over \(\mathcal{B}\) is written as
\begin{equation}
\varepsilon_{\mathrm{tot}}(\mathcal{B})
=
\sum_{k\in\mathcal{B}}
\left|
\sum_{q=0}^{Q_c-1}
A_q\Lambda_{k\leftarrow k_{c,q}}
\right|^{2}.
\label{eq:tot_unweighted}
\end{equation}
This expression contains the individual leakage-power terms as well as
coherent cross terms between different chirps. Hence, it captures both
constructive and destructive summation on subcarriers affected by multiple
CBSs.

The channel-weighted coherent contamination power then becomes:
\begin{equation}
\varepsilon_{\mathrm{tot}}^{(H)}(\mathcal{B})
=
\sum_{k\in \mathcal{B}}
|H[k]|^{2}
\left|
\sum_{q=0}^{Q_c-1}
A_q\Lambda_{k\leftarrow k_{c,q}}
\right|^{2}.
\label{eq:tot_weighted}
\end{equation}
When the interference power is averaged over many independent, uniformly distributed chirp-phase realizations, the coherent cross terms vanish in expectation and the model reduces to the non-coherent average-power approximation. Since the embedded chirp components are deterministic, the coherent models in
\eqref{eq:tot_unweighted} and \eqref{eq:tot_weighted} are used in the
subsequent analysis.

The corresponding individual per-chirp contamination power is evaluated as:
\begin{equation}
\varepsilon_q^{(H)}(m)=|A_q|^{2}\sum_{k\in \mathcal{B}_q}|H[k]|^{2}\,
\big|\Lambda_{k\leftarrow k_{c,q}}\big|^{2}.
\label{eq:perchirp_eps_H}
\end{equation}

If the sets \(\{\mathcal{B}_q\}\) are pairwise disjoint, then
\(|\mathcal{U}_m|=2mQ_c\) and the coherent model in
\eqref{eq:tot_unweighted}--\eqref{eq:tot_weighted} reduces to the sum of the
individual per-chirp powers. When the sets overlap, we have \(|\mathcal{U}_m|<2mQ_c\), and the shared subcarriers receive coherent
multi-CBS leakage. This leakage may add either constructively or destructively,
depending on the chirp phases, amplitudes, and CBS positions. These quantities
are used for the design criteria in the next section.
\vspace{-1.0em}
\subsection{Design Criteria for CAS Evaluation}\label{sec:choos_m}
In this subsection, we establish design criteria for CAS evaluation using an SINR-based criterion that specifies the maximum tolerable SINR degradation on the data-carrying subcarriers due to chirp leakage. This SINR-based criterion is then translated into explicit constraints for both the transmitter and the receiver. At the transmitter, it sets the minimum spacing $Q$ required between adjacent CBSs. At the receiver, it determines the value of $m$, which specifies how many adjacent subcarriers on each side of a CBS are included in the CAS evaluation. Together, these parameters provide a practical basis for controlling CAS while preserving reliable data detection.

From \eqref{eq:lambda} and \eqref{eq:offset}, the chirp-induced interference {power} at offset $\Delta$ can be written as
\begin{equation}
J(\Delta) = |A_{k_c}|^2 \, |\Lambda(\Delta)|^2
\;\;\Leftrightarrow\;\;
J_{k_c}(k)= |A_{k_c}|^2\,|\Lambda_{k\leftarrow k_c}|^2.
\label{eq:J_delta}
\end{equation}
For data subcarriers with average symbol power
$P_{\mathrm{data}} = \mathbb{E}\{|X[k]|^{2}\}$ and noise power $N_0$,
the per-subcarrier SINR at offset $\Delta$ is defined as
\begin{equation}
\mathrm{SINR}(\Delta) = \frac{P_{\mathrm{data}}}{N_0 + J(\Delta)} .
\label{eq:SINR_delta}
\end{equation}
Let us now define the interference-free SINR as $\mathrm{SINR}_0 = P_{\mathrm{data}}/N_0$. Then,
the associated SINR loss at offset $\Delta$ can be written as
\begin{equation}
L(\Delta) = 10\log_{10}\!\left(\frac{\mathrm{SINR}_0}{\mathrm{SINR}(\Delta)}\right)
=10\log_{10}\!\left(1+\frac{J(\Delta)}{N_0}\right).
\label{eq:loss_delta}
\end{equation}
Let $\delta$ (in dB) denote the maximum tolerable SINR loss limit on the data-carrying subcarriers, representing the maximum degradation that can be accepted, while maintaining reliable communication performance. Based on this limit, we define the corresponding tolerance threshold $J_{\mathrm{th}}$ as the maximum allowable accumulated CAS power that keeps the SINR degradation within $\delta$, which we denote as
\begin{equation}
J_{\mathrm{th}} = N_0\!\left(10^{\delta/10}-1\right).
\label{eq:Jth}
\end{equation}
At the receiver, $m$ is selected so that the single-sided evaluated subcarrier region around a CBS encompasses all data-carrying subcarriers, whose contamination power exceeds the tolerance threshold. Therefore, $m$ is determined by the maximum subcarrier offset at which the contamination power still remains above this threshold. This is represented as
\begin{equation}
m = \max\left\{\,|\Delta| \ge 1 : J(\Delta)>J_{\mathrm{th}}\,\right\}.
\label{eq:m_choice}
\end{equation}
Given \eqref{eq:m_choice}, all subcarriers satisfying $|\Delta|>m$ incur an SINR degradation below the tolerance $\delta$ and can be reliably decoded without explicit interference mitigation.

With the receiver side value of $m$ established, we now shift our focus to the transmitter to govern the placement of multiple chirps. To ensure that the intermediate data subcarriers do not experience excessive overlapping interference, the transmitter placement strategy must account for the required spectral efficiency. If overlap between the affected subcarrier sets is to be completely avoided, these sets must be made entirely disjoint so that no constructive summation of leakage power occurs. The separation $Q$ between two adjacent CBSs must satisfy:
\begin{equation}
    Q \ge 2m + 1. \quad
\label{eq:valu_q}
\end{equation}
Conversely, to achieve higher resource density, the chirps may be packed more tightly, so that their affected sets intersect ($Q \le 2m$). In this overlap regime, we allow the aggregate contamination on the intermediate subcarriers to exceed the tolerance threshold $J_{\mathrm{th}}$, provided that it does not cause unrecoverable decoding failure. We define the decodability threshold $J_{dec}$, which represents the absolute maximum interference power the communication link can endure. Let $\gamma_{dec}$ (in linear scale) denote the minimum post-equalization SINR required for meeting the target error rate for the active Modulation and Coding Scheme (MCS). The corresponding interference limit is written as
\begin{equation}
J_{\mathrm{dec}} = \frac{P_{\mathrm{data}}}{\gamma_{\mathrm{dec}}}-N_0.
\label{eq:Jsig}
\end{equation}
The separation must guarantee that the coherent aggregate contamination from
both adjacent chirps onto any intermediate data subcarrier remains below the
decodability limit. Thus, the minimum required spacing \(Q\) is constrained by
\begin{equation}
\max_{1 \le \Delta < Q}
\left|
A_{k_{c,1}}\Lambda(\Delta)
+
A_{k_{c,2}}\Lambda(\Delta-Q)
\right|^{2}
\le J_{\mathrm{dec}}.
\label{eq:coherent_spacing_constraint}
\end{equation}
This condition accounts for the relative phases of the two chirp components,
so the overlap region may experience either constructive or destructive
summation, depending on \(A_{k_{c,1}}\), \(A_{k_{c,2}}\), and on the corresponding
leakage kernels.
These SINR-based design criteria identify when CAS becomes harmful and how the separation between adjacent CBSs and the receiver width should be selected, but they do not suppress the resultant deterministic leakage once the chirps are placed. This motivates the contamination-aware receiver developed in the next section, which estimates and cancels the chirp-induced interference on the affected data subcarriers prior to equalization.
\vspace{-1.5em}
\section{Contamination-Aware Receiver}
\label{sec:careceiver}
This section develops a receiver architecture that explicitly accounts for the deterministic chirp leakage produced by the CBSs. We first characterize the per-subcarrier aggregate leakage induced by the CBSs and introduce outage metrics that summarize the severity of the interference on the data subcarriers. We then propose a contamination-aware mitigation strategy that estimates the unknown chirp coefficients, synthesizes an interference replica weighted by the channel, and actively cancels it from the affected data subcarriers prior to equalization.
\vspace{-1.0em}
\subsection{Aggregate Spectral Leakage and Outage Metrics}
\label{subsec:profile_metrics}
Given the fundamental parameter selection rules established in Sec.~\ref{sec:choos_m},
we now quantify the effective impact of chirp leakage across the entire OFDM resource block. For the chosen value of $m$, we define the composite affected set as the union of the individual affected subcarrier sets:
\begin{equation}
\mathcal{U}_m = \bigcup_{k_c\in\mathcal{K}_{\mathrm{chirp}}} \mathcal{B}(k_c,m).
\label{eq:Um_def}
\end{equation}

On any data subcarrier \(k\in\mathcal{K}_{\mathrm{data}}\), we define the total
leakage interference power using the coherent accumulation model established in
\eqref{eq:tot_weighted}. Hence, the aggregate CAS power on subcarrier \(k\) is
\begin{equation}
J_{\mathrm{tot}}(k)
=
|H[k]|^{2}
\left|
\sum_{k_c\in\mathcal{K}_{\mathrm{chirp}}}
A_{k_c}\Lambda_{k\leftarrow k_c}
\right|^{2}.
\label{eq:Jtot_def}
\end{equation}
For any affected set $\mathcal{B}$, the total channel-weighted interference power over that set is obtained by summing the corresponding per-subcarrier interference contributions as follows:
\begin{equation}
\varepsilon_{\mathrm{tot}}^{(H)}(\mathcal{B})=\sum_{k\in \mathcal{B}} J_{\mathrm{tot}}(k).
\label{eq:eps_tot_sum_Jtot}
\end{equation}
To rigorously evaluate this localized interference, we apply the pair of receiver-oriented thresholds defined in Section III-B. The tolerance threshold $J_{th}$ identifies subcarriers whose contamination violates the prescribed SINR-loss budget, while the decodability threshold $J_{dec}$ distinguishes between contaminated subcarriers that remain recoverable at the selected operating point and severely impaired subcarriers that necessitate explicit mitigation at the selected SINR operating point.

We quantify this receiver-side interference using statistical exceedance fractions and a peak-severity metric. Over the data-subcarrier set $\mathcal{K}_{data}$, we first define the contaminated fraction using $J_{th}$ as
\begin{equation}
p_{\mathrm{c}} = \frac{1}{|\mathcal{K}_{\mathrm{data}}|}
\sum_{k\in\mathcal{K}_{\mathrm{data}}} \mathbf{1}\!\left\{J_{\mathrm{tot}}(k) > J_{\mathrm{th}}\right\},
\label{eq:psig}
\end{equation}
where $p_c$ represents the contaminated fraction explicitly, $p_c$ is computed by applying the indicator function $\mathbf{1}\{\cdot\}$ to evaluate whether the accumulated interference power $J_{tot}(k)$ strictly exceeds the tolerance threshold $J_{th}$ for each individual subcarrier index $k$ within the data set $\mathcal{K}_{data}$, and subsequently normalizing this discrete sum by the total cardinality of the data subcarriers $|\mathcal{K}_{data}|$. To evaluate the extreme cases where data is unrecoverable, we define the strict outage fraction as
\begin{equation}
p_{out} = \frac{1}{|\mathcal{K}_{\mathrm{data}}|}
\sum_{k\in\mathcal{K}_{\mathrm{data}}} \mathbf{1}\!\left\{J_{\mathrm{tot}}(k) > J_{\mathrm{dec}}\right\}.
\label{eq:pU}
\end{equation}
Similarly to $p_c$, $p_{\mathrm{out}}$ denotes the fraction of subcarriers whose interference exceeds the decodability threshold $J_{\mathrm{dec}}$, thereby indicating the portion of data symbols that are unrecoverable under the selected MCS. While these system-level fractions capture the proportion of contaminated subcarriers across the resource block, they do not quantify the maximum interference intensity. To capture this maximum intensity, we define the peak interference-to-threshold ratio:
\begin{equation}
\Gamma = \max_{k\in\mathcal{K}_{\mathrm{data}}}\frac{J_{\mathrm{tot}}(k)}{J_{\mathrm{th}}}.
\label{eq:Gamma}
\end{equation}
The metric pair $(p_c,\Gamma)$ provides two complementary measures of CAS severity. Here, $\Gamma$ quantifies the maximum interference power attained on any individual subcarrier by chirp leakage. This decoupling is strictly necessary for evaluating the overlap mechanism of multiple chirps. The tighter placement of CBSs reduces the total number of degraded subcarriers (achieving a lower $p_c$), but results in constructive interference accumulation on the shared subcarriers (achieving a higher $\Gamma$). This mechanism results in an error floor in the bit error ratio (BER) performance. Consequently, mitigating these severe interference peaks requires an active cancellation strategy that explicitly estimates the unknown chirp amplitudes and subtracts the deterministic leakage prior to data recovery.
\subsection{Chirp Parameter Estimation and CAS Mitigation}
\label{subsec:receiver_pipeline}

To suppress the severe localized interference peaks characterized by $\Gamma$ and mitigate the resultant error floors, we implement a contamination-aware receiver that exploits the deterministic leakage kernel. The receiver first forms the effective chirp-rate estimate from the sensing path to form the deterministic leakage kernel, applies this model to estimate the unknown complex chirp amplitudes on the reserved CBSs, and then uses these estimates to reconstruct and subtract the chirp-induced interference on the data subcarriers prior to equalization and demodulation.

Let $\hat{H}[k]$ denote the channel's frequency response estimate on subcarrier $k$. Pilot-aided OFDM channel estimation methods~\cite{875230} can be used in practice. Unless otherwise stated, in our simulations we assume perfect channel knowledge
to isolate the impact of CAS and CRM from channel-estimation errors. The
imperfect channel state information (CSI) case is evaluated separately in Fig.~\ref{fig:imperfect_csi}. Over \(\mathcal K_{\mathrm{chirp}}\) defined in \eqref{eq:k_chirp_q}, we define the diagonal channel matrix as
\begin{equation}
\hat{\mathbf H}_c
=
\mathrm{diag}
\big\{
\hat{H}[k_{c,0}],\hat{H}[k_{c,1}],\ldots,\hat{H}[k_{c,Q_c-1}]
\big\}.
\label{eq:Hc_def}
\end{equation}
We collect the FFT outputs observed on these reserved CBSs into
\begin{equation}
\ Y_c
=
\big[
Y[k_{c,0}],Y[k_{c,1}],\ldots,Y[k_{c,Q_c-1}]
\big]^T,
\label{eq:yc_def}
\end{equation}
and the corresponding unknown complex chirp amplitudes into
\begin{equation}
\mathbf a
=
\big[
A_{k_{c,0}},A_{k_{c,1}},\ldots,A_{k_{c,Q_c-1}}
\big]^T.
\label{eq:a_def}
\end{equation}

Because the discrete chirp response depends on the effective received chirp rate, the coupling among the CBS observations is parameterized by \(\mu\). When multiple chirps are embedded, the FFT sample observed on a given reserved CBS is generally not solely due to its assigned chirp. Rather, it also contains deterministic leakage contributions from the other chirps. Consequently, the CBS observations are coupled, and the chirp amplitudes cannot be estimated independently on a per-CBS basis. To capture this coupling, \(S_c(\mu)\) is introduced as the linear observation matrix describing how the unknown chirp amplitudes combine across the reserved CBS measurements. We therefore define the CBS coupling matrix as
\begin{equation}
\mathbf S_c(\mu)=
\begin{bmatrix}
s_{0,0} & s_{0,1} & \cdots & s_{0,Q_c-1}\\
s_{1,0} & s_{1,1} & \cdots & s_{1,Q_c-1}\\
\vdots & \vdots & \ddots & \vdots\\
s_{Q_c-1,0} & s_{Q_c-1,1} & \cdots & s_{Q_c-1,Q_c-1}
\end{bmatrix},
\label{eq:Sc_compact}
\end{equation}
whose entries are given by
\begin{equation}
s_{r,s}(\mu)
=
\Lambda_{k_{c,r}\leftarrow k_{c,s}}(\mu),
\qquad r,s=0,\ldots,Q_c-1.
\label{eq:Sc_matrix}
\end{equation}
Thus, the \(s\)th column of \(\mathbf S_c(\mu)\) describes the leakage pattern produced across the reserved CBS observations by the chirp transmitted on \(k_{c,s}\), while the \(r\)th row collects all chirp contributions observed on CBS \(k_{c,r}\). The diagonal entries describe the self-contributions of the chirps on their respective CBSs, whereas the off-diagonal entries quantify the leakage coupled from other CBSs.

Since the chirp subcarriers are reserved and do not carry data symbols, their FFT outputs provide observations of the chirp components only. The stacked CBS observations therefore satisfy
\begin{equation}
\mathbf Y_c
=
\hat{\mathbf H}_c\,\mathbf S_c(\mu)\,\mathbf a
+
\mathbf v_c,
\label{eq:chirp_obs_model}
\end{equation}
where \(\mathbf v_c\) denotes the receiver-noise vector over the CBSs.

To estimate the chirp amplitudes, we form the channel-compensated observation as
\begin{equation}
\mathbf Y_c'
=
\hat{\mathbf H}_c^{-1}\mathbf Y_c.
\label{eq:yc_prime_def}
\end{equation}
Substituting \eqref{eq:chirp_obs_model} into \eqref{eq:yc_prime_def} yields
\begin{equation}
\mathbf Y_c'
=
\mathbf S_c(\mu)\,\mathbf a
+
\mathbf v_c',
\label{eq:comp_obs_model}
\end{equation}
where
\(
\mathbf v_c'
=
\hat{\mathbf H}_c^{-1}\mathbf v_c.
\)
In monostatic operation, the base station knows the embedded chirp design parameters \textit{a priori}. Hence, using the channel estimate available at the base station, the chirp leakage can be reconstructed directly on the data subcarriers without requiring a separate leakage-estimation step. 
The \(\hat{\mu}\)-dependent regularized least-squares (R-LS) estimator assumes that the chirp-rate estimate
obtained from the sensing branch is available to the receiver; hence, this form
is intended for the monostatic/shared-LO architecture \cite{8076906} considered in this treatise.
A standalone communication UE that does not process radar echoes cannot
independently obtain \(\hat{\mu}\) or form \(\mathbf{S}_c(\hat{\mu})\), unless
this sensing-side estimate is explicitly signalled to it. Under this availability
assumption, the chirp amplitudes are estimated using
\begin{equation}
\hat{\mathbf a}
=
\arg\min_{\mathbf a}
\left(
\|\mathbf Y_c'-\mathbf S_c(\hat{\mu})\mathbf a\|_2^2
+
\alpha\|\mathbf a\|_2^2
\right),
\label{eq:rls_problem}
\end{equation}
whose closed-form solution is
\begin{equation}
\hat{\mathbf a}
=
\left(
\mathbf S_c^H(\hat{\mu})\mathbf S_c(\hat{\mu})
+
\alpha\mathbf I
\right)^{-1}
\mathbf S_c^H(\hat{\mu})\mathbf Y_c'.
\label{eq:rls_solution}
\end{equation}
Here, \(\alpha\ge 0\) is a small regularization parameter introduced for improving numerical stability when the coupling matrix is poorly conditioned, while \(\alpha=0\) reduces to ordinary least squares.

Once \(\hat{\mathbf a}\) has been obtained, the receiver proceeds to interference reconstruction and cancellation on the data subcarriers. Using the estimated chirp amplitudes, the chirp-induced interference on each data subcarrier \(k\in\mathcal K_{\mathrm{data}}\) is reconstructed as
\begin{equation}
\hat{I}[k]
=
\hat{H}[k]
\sum_{k_c\in\mathcal K_{\mathrm{chirp}}}
\hat{A}_{k_c}\,
\Lambda_{k\leftarrow k_c}(\hat{\mu}),
\qquad
k\in\mathcal K_{\mathrm{data}}.
\label{eq:Ik_hat}
\end{equation}
The resultant interference-mitigated observation is then
\begin{equation}
\tilde Y[k]
=
Y[k]-\hat I[k],
\qquad k\in\mathcal{K}_{\mathrm{data}}.
\label{eq:Y_tilde}
\end{equation}
Subsequently, standard single-tap minimum mean-square error (MMSE) equalization is applied to the interference-mitigated data subcarriers, which yields
\begin{equation}
\tilde Z[k]
=
\frac{\hat H^{*}[k]}
{|\hat H[k]|^{2}+N_{0}}\,
\tilde Y[k],
\qquad
k\in\mathcal{K}_{\mathrm{data}},
\label{eq:mmse_equalizer}
\end{equation}
where \((\cdot)^*\) denotes complex conjugation and \(N_0\) is the noise variance.
To quantify the communication side of the ISAC tradeoff, we first define the
actual chirp-induced interference on data subcarrier \(k\) from
\eqref{eq:yk_model} as
\begin{equation}
I[k]
=
H[k]\!\!\sum_{k_c\in\mathcal{K}_{\mathrm{chirp}}}\!\!
A_{k_c}\Lambda_{k\leftarrow k_c},
\qquad k\in\mathcal{K}_{\mathrm{data}}.
\label{eq:true_interference}
\end{equation}
Let \(\chi\in\{\mathrm{agn},\mathrm{aware}\}\) denote the receiver strategy,
where ``agn'' represents the CAS-agnostic receiver and
``aware'' represents the proposed CAS-aware receiver. The residual
interference power after receiver processing is defined as
\begin{equation}
J_{\mathrm{res}}^{(\chi)}(k)
=
\mathbb{E}\!\left\{
\left|I[k]-\hat{I}^{(\chi)}[k]\right|^2
\right\},
\qquad k\in\mathcal{K}_{\mathrm{data}},
\label{eq:residual_interference}
\end{equation}
where \(\hat{I}^{(\chi)}[k]\) denotes the interference estimate used by the
receiver. For the CAS-agnostic receiver,
\(\hat{I}^{(\mathrm{agn})}[k]=0\), and hence
\(J_{\mathrm{res}}^{(\mathrm{agn})}(k)=J_{\mathrm{tot}}(k)\) of
\eqref{eq:Jtot_def}. For the proposed CAS-aware receiver,
\(\hat{I}^{(\mathrm{aware})}[k]=\hat{I}[k]\), where \(\hat{I}[k]\) is given
by \eqref{eq:Ik_hat}; therefore,
\(J_{\mathrm{res}}^{(\mathrm{aware})}(k)\) represents the remaining
chirp-induced interference after cancellation. Both the useful and the
residual interference terms are referred to a common post-equalization
scale, so that the single-tap equalizer gain of \eqref{eq:mmse_equalizer}
cancels in the resultant SINR.

Using this residual interference, the effective spectral efficiency can be formulated as
\begin{equation}
\eta_{\mathrm{eff}}^{(\chi)}
=
\frac{1}{N}
\sum_{k\in\mathcal{K}_{\mathrm{data}}}
\log_2
\left(
1+
\frac{P_{\mathrm{data}}}
{N_0+J_{\mathrm{res}}^{(\chi)}(k)}
\right).
\label{eq:eta_eff}
\end{equation}
This metric accounts for both the data-resource loss caused by reserving CBSs
for sensing and the residual CAS experienced by the remaining data
subcarriers. Compared to the interference-free OFDM spectral efficiency given by
\begin{equation}
\eta_0
=
\frac{|\mathcal{K}_{\mathrm{act}}|}{N}
\log_2
\left(
1+\frac{P_{\mathrm{data}}}{N_0}
\right),
\label{eq:eta_zero}
\end{equation}
the corresponding spectral-efficiency loss is
\begin{equation}
\Delta\eta^{(\chi)}
=
\eta_0-\eta_{\mathrm{eff}}^{(\chi)}.
\label{eq:delta_eta}
\end{equation}
The loss \(\Delta\eta^{(\chi)}\) includes both the fixed resource penalty
caused by reserving the CBSs and the additional loss due to residual CAS.
Since both receiver strategies use the same CBS allocation, the difference
between the CAS-aware and CAS-agnostic curves is caused only by their
different residual-interference levels.
The complexity of the proposed CAS-aware receiver is dominated by the R-LS
estimation over the \(Q_c\) CBSs and the interference reconstruction over the
data subcarriers affected. Solving \eqref{eq:rls_solution} requires
\(\mathcal{O}(Q_c^3)\) operations for a \(Q_c\times Q_c\) matrix factorization.
When the chirp placement and \(\hat{\mu}\) remain fixed, the matrix can be
precomputed, reducing the per-symbol estimation cost to
\(\mathcal{O}(Q_c^2)\). Let
\(N_u=|\mathcal{U}_m\cap\mathcal{K}_{\mathrm{data}}|\) denote the number of data
subcarriers where cancellation is applied. The reconstruction in
\eqref{eq:Ik_hat} requires \(\mathcal{O}(N_uQ_c)\) operations and
\(\mathcal{O}(N_uQ_c+Q_c^2)\) memory. Since \(Q_c\ll N\) and cancellation is
localized, the complexity remains modest compared with the OFDM FFT complexity
\(\mathcal{O}(N\log_2N)\). In the simulated case, \(N=256\) and \(Q_c=12\), the R-LS step only requires a \(12\times12\) matrix to solve. 

The proposed architecture directly suppresses the deterministic chirp leakage characterized by $\Gamma$, thereby restoring communication reliability across all chirp-placement scenarios. While this receiver protects the communication link against contamination, an ISAC system must also preserve sensing performance. Therefore, the next section investigates CRM and develops a complementary sensing-side refinement to maintain coherent processing gain.
\vspace{-1.0em}
\section{Chirp-Rate Mismatch and Its Impact on Sensing}
\label{sec:crm}
The second impairment we consider is  CRM. In contrast to CAS, which primarily appears as deterministic
adjacent-subcarrier contamination in the OFDM demodulator through the leakage kernel $\Lambda(\cdot)$ derived in Section \ref{sec:system_model},
CRM is a sensing-side impairment, where the chirp embedded on the CBS is observed with an
effective rate that differs slightly from the nominal design rate. Such a deviation may result from Doppler shifts and receiver synchronization errors, both of which can distort the phase evolution across the coherent processing interval. When the
receiver carries out dechirping using the nominal design rate, the post-dechirp samples retain a residual quadratic phase, whenever
the effective received rate differs from the nominal one, which reduces the coherent integration gain and thereby
degrades the sensing performance.

Let us consider the case where we embed a linear chirp on a designated OFDM subcarrier $k_c$ within an OFDM symbol of length $N$. Let $\mu$
denote the nominal chirp-rate parameter used at the transmitter, and let $\mu^{(\mathrm{rx})}$ denote the
effective chirp-rate parameter of the received CBS component. If the receiver dechirps using the nominal rate
$\mu$, the resultant mismatch is
\begin{equation}
\xi_{\mu}^{(0)}= \mu-\mu^{(\mathrm{rx})}.
\label{eq:crm_mismatch_nominal}
\end{equation}
The quantity $\xi_{\mu}^{(0)}$ is not assumed known at the receiver, while it is introduced to characterize the loss induced by the CRM.

Let $y[n]$ denote the received TD samples after CP removal, for $n=0,...,N-1$. Isolating subcarrier $k_c$ and dechirping with the nominal parameter $\mu$ yields the signal sequence
\begin{equation}
\widetilde{y}_{k_c}[n]= y[n]\exp\!\Big(-j\frac{2\pi k_c n}{N}\Big)\exp\!\Big(-j\pi\mu(n/N)^2\Big).
\label{eq:crm_dechirp}
\end{equation}
By considering only the desired CBS component and representing the channel response by $H[k_c]$, the dechirped signal in \eqref{eq:crm_dechirp} can be expressed as
\begin{equation}
\widetilde{y}_{k_c}[n]= H[k_c]A_{k_c}\exp\!\Big(-j\pi\,\xi_{\mu}^{(0)}(n/N)^2\Big),
\label{eq:crm_residual_phase}
\end{equation}
which shows that CRM induces a residual quadratic phase
error across the coherent processing interval when the signal
is dechirped at the nominal rate.
This residual term is a chirp-domain synchronization-type mismatch.
Conventional OFDM synchronization mainly corrects constant and linear phase
errors, such as common phase error (CPE), carrier-frequency offset (CFO), and
sampling/timing offset~\cite{948268,4287203}. By contrast, CRM produces the quadratic phase term
\(-\pi\xi_{\mu}^{(0)}(n/N)^2\), which is second order in the sample index \(n\).
Therefore, it cannot be removed by conventional constant- or linear-phase
compensation unless \(\xi_{\mu}^{(0)}=0\), motivating the CRM-aware refinement
below.

To assess the effect of chirp-rate mismatch on sensing, we form a coherent
statistic by summing the dechirped received samples over the observation
interval. This statistic is useful because, when the dechirping rate matches the effective received chirp rate, the desired chirp component is phase-aligned across the observation interval and therefore adds coherently, yielding the maximum processing gain. By contrast, when chirp-rate mismatch is present, a residual quadratic phase remains across the samples, so they no longer combine perfectly and the coherent gain is reduced. The coherent statistic associated with the CBS $k_c$ is defined as

\begin{equation}
r_{k_c}= \frac{1}{\sqrt{N}}\sum_{n=0}^{N-1}\widetilde{y}_{k_c}[n].
\label{eq:crm_stat}
\end{equation}
Under chirp-rate mismatch, these statistics exhibit a deterministic reduction in coherent gain. Taking the expectation of $r_{k_c}$ with respect to the zero-mean receiver noise yields:
\begin{equation}
\mathbb{E}\{r_{k_c}\}= H[k_c]A_{k_c}\sqrt{N}\,\Psi(\xi_{\mu}^{(0)}),
\label{eq:crm_mean_r}
\end{equation}
where
\begin{equation}
\Psi(\xi_{\mu})= \frac{1}{N}\sum_{n=0}^{N-1}\exp\!\Big(-j\pi\,\xi_{\mu}(n/N)^2\Big).
\label{eq:crm_Gamma}
\end{equation}
The coherent processing gain normalized by its value under perfect chirp-rate matching is
\begin{equation}
G(\xi_{\mu})= |\Psi(\xi_{\mu})|^2,\qquad 0\leq G(\xi_{\mu})\leq 1,\ \ G(0)=1.
\label{eq:crm_gain}
\end{equation}
The factor $G(\xi_{\mu})$ deterministically scales the post-dechirp coherent signal-to-noise ratio (SNR) on the CBS and therefore explains the
high-SNR sensing degradation observed under rate mismatch in Sec. \ref{sec:sim_setup}.

The preceding analysis motivates a CRM-aware dechirping refinement step at the receiver. Prior to forming the coherent
statistics, the receiver replaces the nominal rate by an estimate $\hat{\mu}$ selected for maximizing the coherent
concentration of the CBS component over the observation window. Specifically, let us define the rate-dependent coherent
statistics as
\begin{equation}
r_{k_c}(\tilde{\mu})= \frac{1}{\sqrt{N}}\sum_{n=0}^{N-1} y[n]\exp\!\Big(-j\frac{2\pi k_cn}{N}\Big)\exp\!\Big(-j\pi\tilde{\mu}(n/N)^2\Big),
\label{eq:rkc_mu}
\end{equation}
where $\tilde{\mu}\in\mathcal{M}_{\mu}$ is a candidate dechirping rate, $k_c$ is the CBS index, and $n=0,\ldots,N-1$ represent the index of the $N$ TD samples after CP removal. The factor $\exp(-j2\pi k_cn/N)$ shifts the CBS to baseband, while
$\exp(-j\pi\tilde{\mu}(n/N)^2)$ applies dechirping under the hypothesized rate $\tilde{\mu}$. The effective rate estimate is then
\begin{equation}
\hat{\mu}=\arg\max_{\tilde{\mu}\in\mathcal{M}_{\mu}} |r_{k_c}(\tilde{\mu})|^2,
\label{eq:muhat_mu}
\end{equation}
where the candidate set $\mathcal{M}_{\mu}$ is a narrow grid centered on the nominal design rate, $\Delta_{\mu}$ is the grid spacing, and $D_{\mu}$ determines the number of candidate points tested on each side of $\mu$, such as,

\begin{equation}
\mathcal{M}_{\mu}= \big\{\tilde{\mu}:\ \tilde{\mu}=\mu+i\Delta_{\mu},\ i=-D_\mu,\ldots,D_\mu\big\}.
\label{eq:crm_mu_grid}
\end{equation}
The refined $\hat{\mu}$ is then used in \eqref{eq:crm_dechirp}, which mitigates the residual quadratic phase
in \eqref{eq:crm_residual_phase} and improves the coherent gain relative to nominal-rate dechirping.
\vspace{-1.0em}
\subsection{Communication-Constrained Sensing Bound}
\label{subsec:comm_constrained_sensing_bound}
The communication-side metric introduced in
Section~\ref{sec:careceiver} can be linked to sensing performance through a
delay-estimation bound for the chirp component. This provides a compact way of
showing how the chirp parameters improve sensing, while at the same time
affecting the communication link through CAS. Recalling the discrete chirp
kernel in \eqref{eq:discrete_chirp_kernel}, the effective chirp bandwidth
satisfies \(B_{\mathrm{chirp}}\approx |\mu|\Delta f\). Thus, increasing
\(|\mu|\) broadens the effective sensing bandwidth and improves the nominal
range resolution \(c/(2B_{\mathrm{chirp}})\).

To quantify this effect, consider the received sensing model
\(r(t)=g\,s(t-\tau)+w(t)\), where \(s(t)\) is the known unit-amplitude chirp,
\(w(t)\) is complex additive white Gaussian noise, and
\(g=A_{k_c}H[k_c]\) is the effective complex gain of the received chirp
component. The Fisher information associated with estimating the delay \(\tau\) is
\(\mathcal{I}_{\tau}=8\pi^2\rho_s\beta_{\mathrm{rms}}^2\)
\cite{vantrees2001partIII}, where \(\rho_s\) is the
effective sensing SNR and \(\beta_{\mathrm{rms}}\) is the root-mean-square (RMS) bandwidth of the
sensing waveform. The RMS bandwidth is defined as
\begin{equation}
\beta_{\mathrm{rms}}^{2}
=
\frac{
\int_{-\infty}^{\infty} (f-\bar f)^2 |S(f)|^2\,df
}{
\int_{-\infty}^{\infty} |S(f)|^2\,df
},
\qquad
\bar f
=
\frac{
\int_{-\infty}^{\infty} f |S(f)|^2\,df
}{
\int_{-\infty}^{\infty} |S(f)|^2\,df
},
\label{eq:rms_bandwidth_tradeoff}
\end{equation}
where \(S(f)\) is the Fourier transform of \(s(t)\), and \(\bar f\) is the
spectral centroid of the chirp energy spectrum. For a linear chirp associated with an approximately uniform spectrum over bandwidth
\(B_{\mathrm{chirp}}\), the RMS bandwidth can be approximated as
\begin{equation}
\beta_{\mathrm{rms}}^{2}
\approx
\frac{1}{B_{\mathrm{chirp}}}
\int_{-B_{\mathrm{chirp}}/2}^{B_{\mathrm{chirp}}/2}
f^{2}\,df
=
\frac{B_{\mathrm{chirp}}^{2}}{12}.
\label{eq:lfm_rms_bandwidth}
\end{equation}
Therefore, the Cramér--Rao bound (CRB) on the delay-estimation
variance satisfies
\begin{equation}
\mathrm{var}(\hat{\tau})
\geq
\mathrm{CRB}_{\tau}
=
\frac{1}{8\pi^{2}\rho_s\beta_{\mathrm{rms}}^{2}}
\approx
\frac{3}{2\pi^{2}B_{\mathrm{chirp}}^{2}\rho_s}.
\label{eq:delay_crb_tradeoff}
\end{equation}
Since the monostatic range is \(R=c\tau/2\), the corresponding
range-estimation variance satisfies
\begin{equation}
\mathrm{var}(\hat{R})
=
\frac{c^{2}}{4}\mathrm{var}(\hat{\tau})
\geq
\frac{c^{2}}{4}\mathrm{CRB}_{\tau}
\triangleq
\mathrm{CRB}_{R}
\approx
\frac{3c^{2}}{8\pi^{2}B_{\mathrm{chirp}}^{2}\rho_s}.
\label{eq:range_crb_tradeoff}
\end{equation}
For a single CBS the received energy of the unit-magnitude chirp sequence is 
\(N|A_{k_c}|^2|H[k_c]|^2\). Hence, the effective sensing SNR can be
approximated as
\(\rho_s=N|A_{k_c}|^{2}|H[k_c]|^{2}/N_0\). Substituting this expression and
\(B_{\mathrm{chirp}}\approx|\mu|\Delta f\) into the range bound gives
\begin{equation}
\mathrm{CRB}_{R}
\approx
\frac{
3c^{2}N_0
}{
8\pi^{2}(|\mu|\Delta f)^2
N|A_{k_c}|^{2}|H[k_c]|^{2}
}.
\label{eq:range_crb_mu_A_tradeoff}
\end{equation}
Equation~\eqref{eq:range_crb_mu_A_tradeoff} shows that increasing \(|\mu|\) or
\(|A_{k_c}|\) improves the sensing bound by increasing the effective chirp
bandwidth or the received sensing SNR, respectively. However, the same
parameters also degrade the communication performance, since a larger \(|\mu|\)
spreads chirp leakage over more data subcarriers and a larger \(|A_{k_c}|\)
increases the leakage power. This motivates selecting \(\mu\) and \(A_{k_c}\)
under a communication constraint, rather than maximizing them independently.
For a maximum allowable spectral-efficiency loss \(\Delta\eta_{\max}\), the
communication-feasible ISAC design set under receiver strategy \(\chi\) is
defined as
\begin{equation}
\mathcal{F}^{(\chi)}(\Delta\eta_{\max})
=
\left\{
(\mu,A_{k_c}):
\Delta\eta^{(\chi)}
\leq
\Delta\eta_{\max}
\right\}.
\label{eq:feasible_tradeoff_set}
\end{equation}
The corresponding communication-constrained sensing bound is
\begin{equation}
\mathrm{CRB}_{R}^{\star,(\chi)}
(\Delta\eta_{\max})
=
\min_{
(\mu,A_{k_c})
\in
\mathcal{F}^{(\chi)}(\Delta\eta_{\max})
}
\mathrm{CRB}_{R}.
\label{eq:comm_constrained_crb}
\end{equation}
This formulation links the allowable communication loss to the best achievable
range-estimation bound under receiver strategy \(\chi\). It also shows that the
chirp-rate parameter \(|\mu|\) and chirp amplitude \(|A_{k_c}|\) should be
chosen jointly according to the prescribed communication constraint.
\vspace{-1.0em}
\section{Simulation Results}
\label{sec:sim_setup}

\begin{table}[!t]
\caption{Simulation Parameters}
\label{tab:simulation_parameters}
\centering
\footnotesize
\setlength{\tabcolsep}{3pt}
\renewcommand{\arraystretch}{0.95}
\begin{tabular}{|c|l|l|}
\hline
\textbf{Symbol} & \textbf{Parameter} & \textbf{Value} \\ \hline
$f_c$ & Carrier frequency & $77$ GHz \\ \hline
$N$ & Subcarriers & $256$ \\ \hline
$\Delta f$ & Subcarrier spacing & $120$ kHz \\ \hline
$f_s$ & Sampling frequency & $30.72$ MHz \\ \hline
$T$ & OFDM duration & $8.33~\mu$s \\ \hline
$T_{\mathrm{CP}}$ & CP duration & $0.57~\mu$s \\ \hline
$T_o$ & Total symbol duration & $8.92~\mu$s \\ \hline
$R$ & Target range & $100$ m \\ \hline
$v$ & Target velocity & $30$ m/s \\ \hline
$Q_m$ & Modulation & 16-QAM \\ \hline
$\mathrm{SNR}$ & Nominal SNR & $20$ dB \\ \hline
$\delta$ & Tolerable SINR loss & $1.0$ dB \\ \hline
$\gamma_{\mathrm{dec}}$ & Decodable SINR limit & $8.2$ dB \\ \hline
$Q_c$ & Number of CBSs & $12$ \\ \hline
$k_{\mathrm{ref}}$ & Reference CBS index & $1$ \\ \hline
$N_{\mathrm{MC}}$ & Monte Carlo realizations & $400$ \\ \hline
$N_{\mathrm{sym}}$ & OFDM symbols & $128$ \\ \hline
$\alpha$ & Regularization factor & $10^{-3}$ \\ \hline
\end{tabular}
\end{table}
This section evaluates the proposed receiver shown in  Fig. \ref{fig:system_diagram}.
The data symbols are normalized as \(P_{\mathrm{data}}=\mathbb{E}\{|X[k]|^2\}\),
and \(\mathrm{SNR}_{\mathrm{data}}=P_{\mathrm{data}}/N_0\). In the chirp-power
sweeps, \(P_{\mathrm{data}}\) and \(N_0\) are fixed, while \(|A_{k_c}|\) is varied
to isolate its effect on sensing accuracy and CAS-induced communication loss.
The multipath channel is a frequency-selective Rayleigh tapped-delay line having $L=8$ taps, where
$h[\ell]\sim\mathcal{CN}(0,p[\ell])$ and the normalized power-delay profile follows
$p[\ell]\propto e^{-\ell/\tau_d}$ with $\tau_d=2$. The channel is quasi-static over an OFDM symbol. The CRM refinement in~\eqref{eq:muhat_mu} uses a candidate grid with spacing $\Delta_{\mu}=0.01$ and $D_{\mu}=20$. We characterize the error performance of communications and the root
mean-square error (RMSE) of range and velocity for the sensing. Table \ref{tab:simulation_parameters} lists the corresponding simulation parameters.
The regularization factor \(\alpha=10^{-3}\) is used as a fixed diagonal-loading
term in the R-LS estimator to improve numerical stability when the chirp-coupling
matrix is ill-conditioned. Since the chirp basis vectors are normalized, this
loading is much smaller than the dominant entries of the normal matrix and
therefore introduces negligible estimation bias. The CRM grid spacing
\(\Delta_{\mu}=0.01\) gives a worst-case nearest-grid error
\(|\delta\mu|\leq\Delta_{\mu}/2=0.005\). Substituting this residual into the
coherent-gain expression in \eqref{eq:crm_gain} gives
\(G(\delta\mu)\approx0.99998\), corresponding to a coherent-processing-gain loss below \(10^{-4}\)~dB. Hence,
the CRM grid selected is sufficiently fine for the simulations considered.
Sensing metrics are obtained using the standard correlation method for range estimation and phase-unwrapping-based Doppler estimation for velocity, adopting the implementation described in \cite{11355872}.
To establish the bounds of communication outage, we evaluate the absolute decodability threshold ($J_{dec}$) assuming a 16-QAM scheme. Specifically, we target an operating point corresponding to MCS Index 13 from 3GPP TS 38.214 \cite{3gpp38214,10757540}. Based on standard 5G NR link-level simulations, this requires a minimum post-equalization SINR ($\gamma_{dec}$) of 8.2 dB \cite{10757540}. Using \eqref{eq:Jsig}, and substituting the nominal operating SNR of 20 dB, this maps to a maximum tolerable interference power of $J_{dec} \approx 0.141$. When the aggregate chirp leakage exceeds this limit, the affected data subcarriers experience severe SINR degradation that significantly increases the probability of decoding errors, motivating the use of the proposed active interference cancellation.
\begin{figure}
    \centering    \includegraphics[scale=0.35]{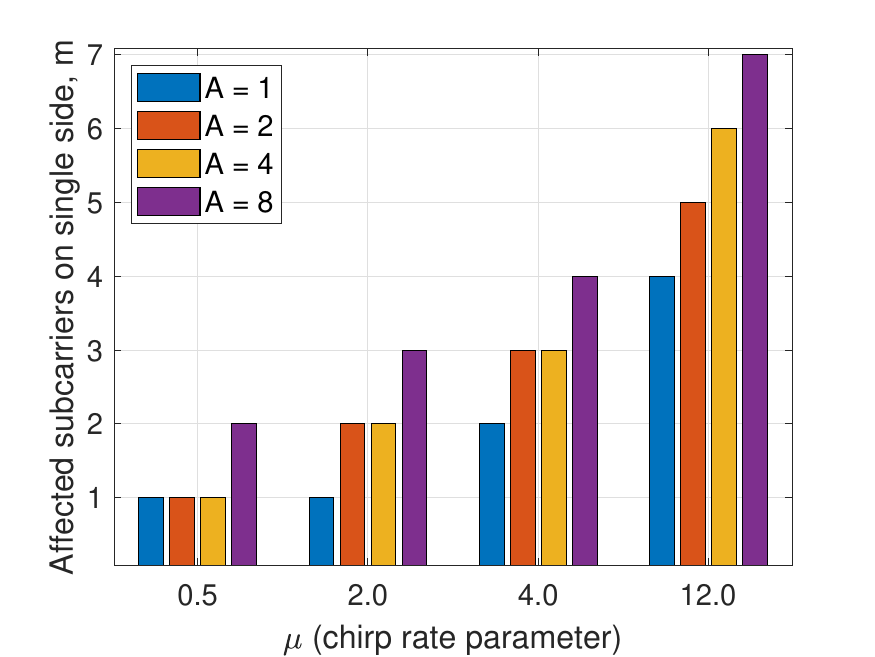} 
\caption{Affected subcarriers on single side of CBS versus chirp rate by changing amplitude.}
\label{fig:m_halfwidth}
\end{figure}

Fig. \ref{fig:m_halfwidth} shows the spectral extent of contamination through the metric \(m\) at selected values of the chirp-rate \(\mu\) and chirp amplitude \(A\). Recall that the metric $m$ denotes the number of adjacent subcarriers, where the deterministic leakage power exceeds the tolerance threshold $J_{th}$, necessitating their inclusion in the interference-mitigation window. The stepwise progression follows from the discrete OFDM grid, where increasing $\mu$ broadens the chirp spectrum so that leakage at successive integer subcarrier offsets crosses $J_{th}$. Consequently, the results demonstrate that increasing the chirp rate or transmit amplitude expands the range of contaminated subcarriers, requiring the receiver to admit a wider neighborhood $m$ to preserve communication reliability on the remaining resource elements.
\begin{figure*}
\centering
\subfloat[]{\includegraphics[height=3.2cm,width=0.32\linewidth]{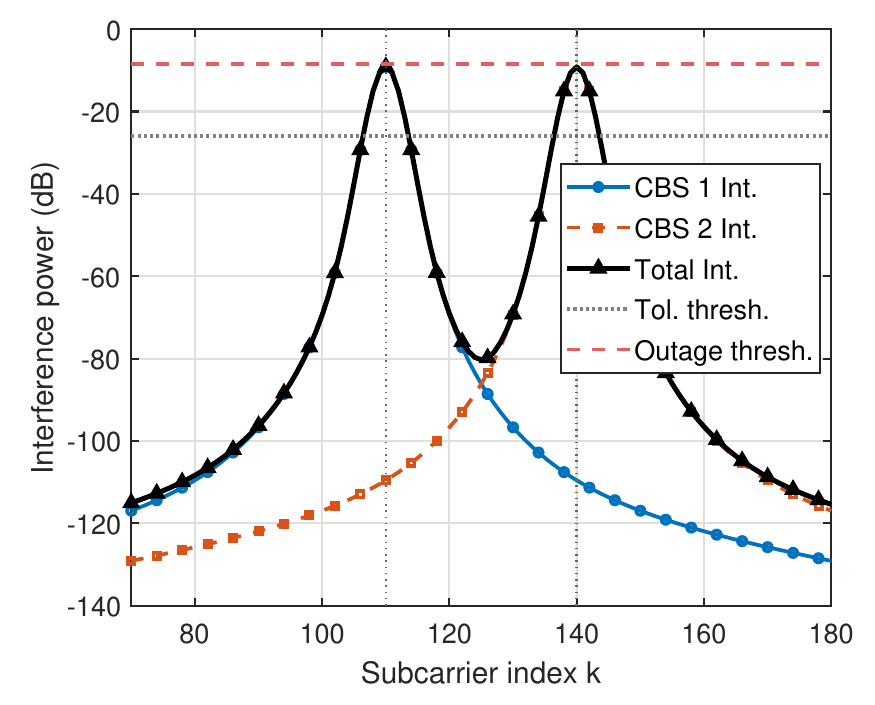}\label{fig:cor_rmse_symbol}}
\subfloat[]{\includegraphics[height=3.2cm,width=0.32\linewidth]{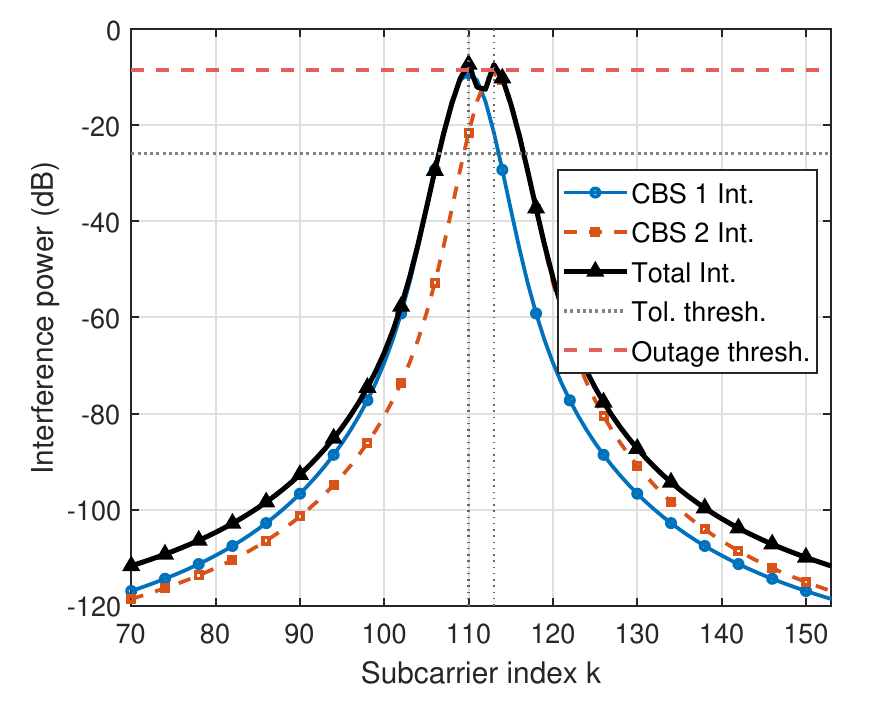}}\label{fig:cor_rmse_slot}
\subfloat[]{\includegraphics[height=3.2cm,width=0.32\linewidth]{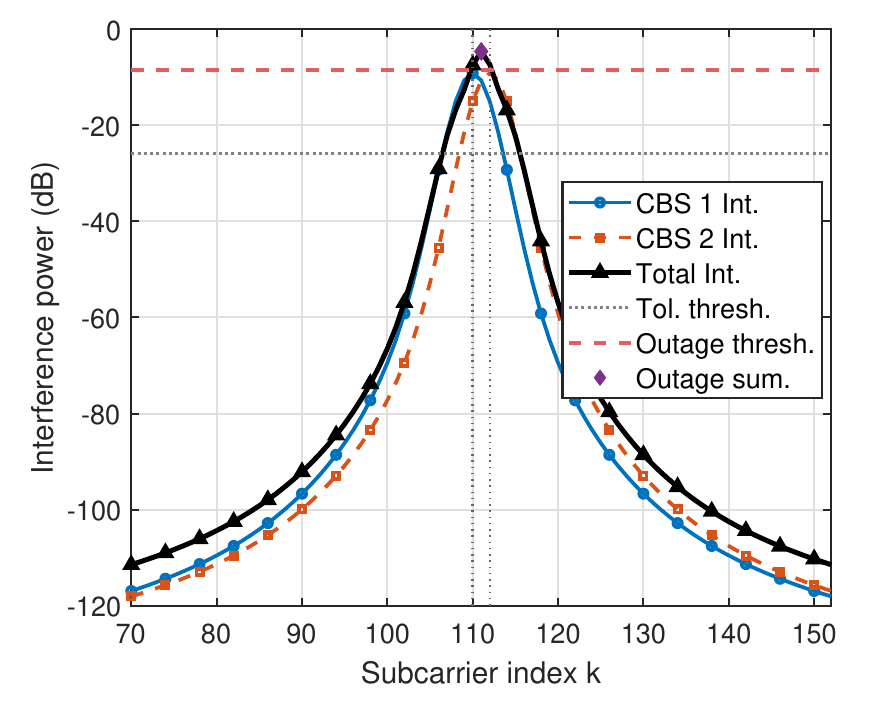}\label{fig:piot_subcarrier}}
\caption{Aggregate interference power ($J_{tot}$) for two CBSs across the three spacing cases: (a) The non-overlapping case with disjoint affected sets. (b) The overlap-recoverable case where accumulated leakage remains below $J_{dec}$. (c) The overlap-outage case where constructive summation exceeds the $J_{dec}$ threshold. In the legends, ``Int.'' denotes interference, while ``Tol. thresh.'', ``Outage thresh.'', and ``Outage sum.'' denote the tolerance threshold, outage threshold, and the summed interference in the outage case, respectively.}\label{fig:OVELAPPING_REGIME}
\end{figure*}

To illustrate how the overlap between the subcarriers affected by the two chirps shapes the contamination profile, we classify the two-chirp placement strategy into three distinct interference cases, shown in Fig.~\ref{fig:OVELAPPING_REGIME}.  Fig. \ref{fig:OVELAPPING_REGIME}(a) demonstrates the non-overlapping case, where the chirp spacing $Q$ is sufficiently large for ensuring that the individual affected sets do not intersect. Consequently, each affected subcarrier is mainly influenced by only a single CBS, so strong peaks caused by overlapping leakage do not occur.  Fig. \ref{fig:OVELAPPING_REGIME}(b) illustrates the overlap-recoverable case, achieved as the subcarrier spacing decreases. Although the spectral footprints intersect to form a composite affected set, the accumulated leakage power $J_{tot}(k)$ remains strictly below the absolute decodability threshold $J_{dec}$. This ensures that data subcarriers in the overlap region remain recoverable despite the spectral interaction.  Finally, Fig. \ref{fig:OVELAPPING_REGIME}(c) shows the overlap-outage case. Here, bringing the chirps closer together makes their leakage combine on the shared intermediate subcarriers, causing the total interference to exceed $J_{\mathrm{dec}}$. This increases the peak interference-to-threshold ratio $\Gamma$, pushes those shared subcarriers into outage, and expands the set of subcarriers that need active interference cancellation.              
\begin{figure*}[!t]
\centering
\subfloat[]{
    \includegraphics[width=0.30\textwidth]{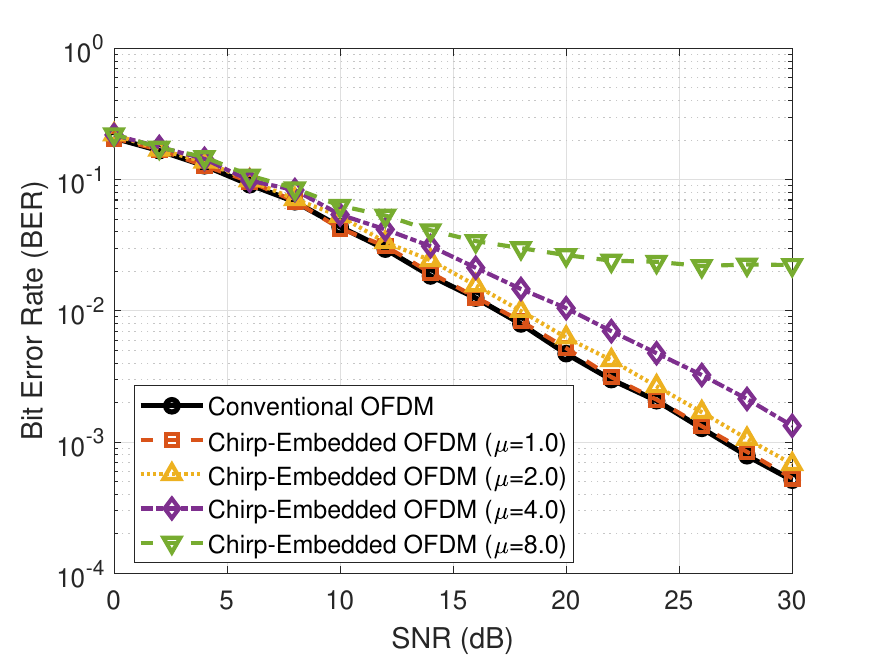}
}
\hfill
\subfloat[]{
    \includegraphics[width=0.30\textwidth]{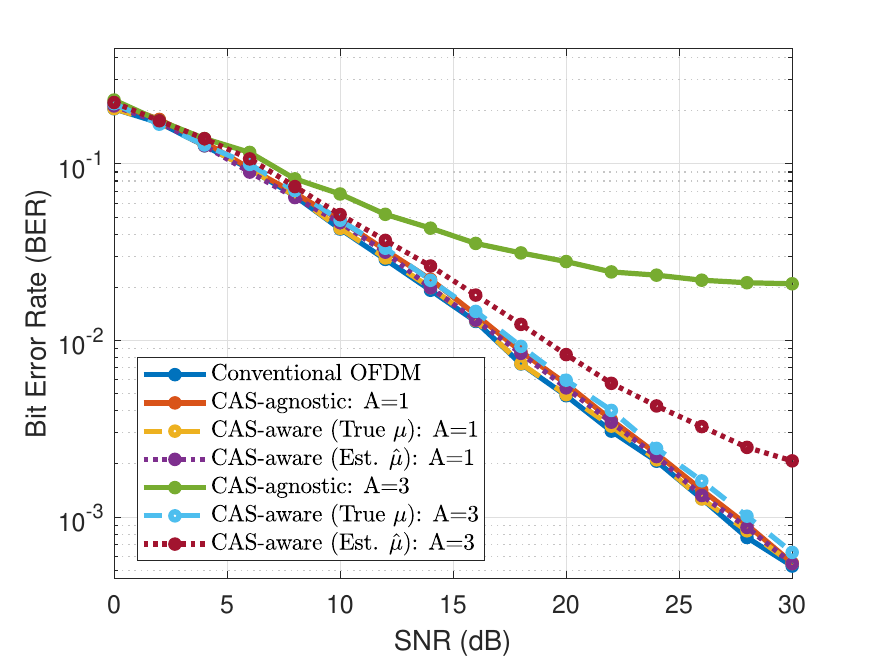}
}
\hfill
\subfloat[]{
    \includegraphics[width=0.30\textwidth]{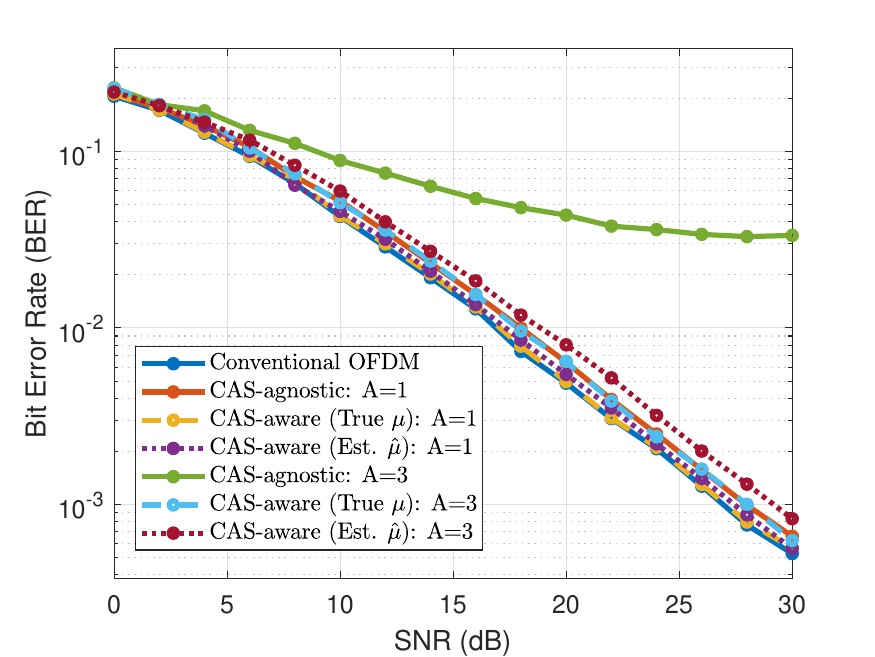}
}
\caption{BER performance of the chirp-embedded OFDM system:
(a) effect of different chirp rates \(\mu\), (b) CBS overlapping
case with \(Q=3\), and (c) CBS separated case with \(Q=9\),
comparing the CAS-agnostic and CAS-aware receivers.}
\label{fig:ber_combined}
\vspace{-2mm}
\end{figure*}

Fig.~\ref{fig:ber_combined}(a) shows the effect of varying the chirp-rate
parameter \(\mu\) in chirp-embedded OFDM on the BER performance. The key
observation is that increasing \(\mu\) broadens the chirp spectrum, so its
deterministic leakage extends more strongly into neighboring subcarriers. This
increases CAS, which raises the effective interference experienced by the
communication symbols. As a result, small \(\mu\) values yield BER curves close
to that of the conventional OFDM, whereas larger \(\mu\) values exhibit a clear
SNR penalty and tend to become more interference-limited at high SNR. Overall,
Fig.~\ref{fig:ber_combined}(a) illustrates a fundamental sensing--communication
tradeoff in which a higher chirp rate may improve the sensing capability, but
also leads to communication degradation, unless suitable mitigation strategies,
such as CAS-aware cancellation or appropriate selection of \(\mu\) and chirp
placement, are employed.

Fig.~\ref{fig:ber_combined}(b) shows the BER performance for the CBS overlapping
placement with \(Q=3\), where the CBSs are closely spaced and their deterministic
leakage overlaps strongly across nearby data subcarriers. As the chirp amplitude
increases from \(A=1\) to \(A=3\), the CAS-agnostic receiver experiences
substantial degradation and becomes interference-limited at moderate-to-high
SNR, leading to an error floor owing to chirp leakage, rather than noise. By
contrast, the CAS-aware receivers efficiently mitigate this deterministic
interference. The receiver using the true chirp rate \(\mu\) achieves better BER
performance and brings the performance close to that of the conventional OFDM
case, where CAS interference is absent. The receiver using the estimated chirp
rate \(\hat{\mu}\) performs similarly, but with a small loss due to chirp-rate
estimation error.

Fig.~\ref{fig:ber_combined}(c) shows the BER of the system for the CBS separated
placement with \(Q=9\), which lowers the aggregate contamination on the data
subcarriers. Consequently, the overall BER is more robust than in the
overlapping case of Fig.~\ref{fig:ber_combined}(b). The CAS-agnostic curves show
a less severe interference-limited behavior and the gap with respect to
conventional OFDM is reduced for the same value of \(A\). The CAS-aware receivers
again provide improved performance and remain close to the conventional OFDM
case, with the true-\(\mu\) receiver performing best and the estimated-\(\mu\)
receiver closely tracking it. Overall, Fig.~\ref{fig:ber_combined}(c) confirms
that increasing the separation between CBSs reduces CAS and improves the
cancellation, especially at larger chirp amplitude values \(A\).

\begin{figure}
    \centering
    \includegraphics[height=4.5cm]{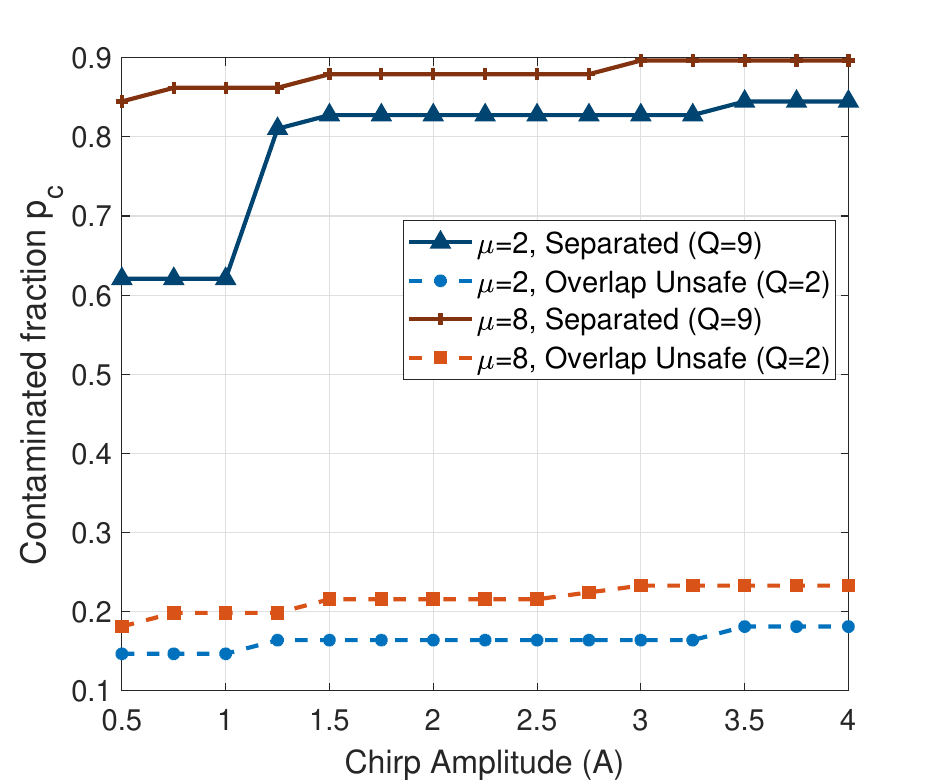}
    \caption{Effect of chirp amplitude and chirp rate on the contaminated fraction \(p_c\).}
    \label{fig:unsafe_bins}
\end{figure}

Fig.~\ref{fig:unsafe_bins} analyzes the contaminated fraction $p_c$ defined in \eqref{eq:psig}, which represents the proportion of data subcarriers where the aggregate interference $J_{tot}(k)$ exceeds the tolerance threshold $J_{th}$. As the chirp amplitude $A$ increases, the overall interference power escalates, causing a larger fraction of data subcarriers to exceed $J_{th}$ and $p_c$ to increase. For the fixed CBS configuration, the higher chirp rate $\mu = 8$ consistently yields larger values of $p_c$ than for the case of $\mu = 2$, because it spreads the interference over more nearby subcarriers and causes more of them to exceed the interference tolerance. When the two placements are compared, the separated case of $Q=9$ yields a substantially larger $p_c$ than the overlap-outage case of $Q=2$. This indicates that greater separation distributes above-threshold contamination across more distinct data subcarriers, whereas smaller separation confines the interference to fewer subcarriers, even if the interference is more severe locally.
\begin{figure}
    \centering
    \includegraphics[scale=0.34]{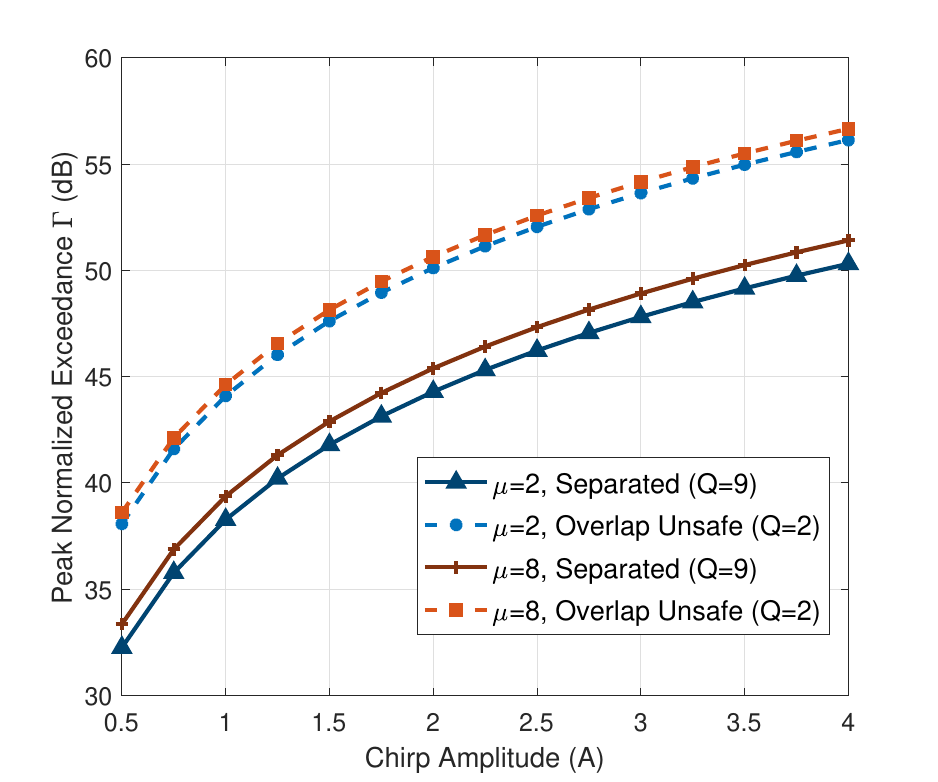} 
\caption{Effect of chirp amplitude and chirp rate on the peak normalized exceedance  $\Gamma$. }
\label{fig:gamma_vs_a}
\end{figure}

Fig.~\ref{fig:gamma_vs_a} characterizes the worst-case CAS severity via the peak normalized exceedance $\Gamma$, defined in \eqref{eq:Gamma}. This metric complements $p_c$ by quantifying how far the most contaminated data subcarrier exceeds the SINR-loss tolerance. Observe that $\Gamma$ increases monotonically with the chirp amplitude $A$, and for a fixed placement, it is larger for a higher chirp rate of $\mu=8$ than for $\mu=2$, reflecting stronger and wider leakage that increases the maximum accumulated contamination. The dominant placement effect is opposite to that observed for $p_c$: the overlap-outage case of $Q=2$ yields a larger $\Gamma$ than the separated case of $Q=9$. This behavior is a direct consequence of affected-set overlap, where tighter  spacing reduces the number of distinct affected subcarriers but causes the subcarriers in the overlap region to accumulate multiple leakage contributions, producing summation-driven peaks that elevate $\Gamma$. Taken together, Fig.~\ref{fig:unsafe_bins} and Fig.~\ref{fig:gamma_vs_a} demonstrate that the pair $(p_c, \Gamma)$ separates the extent of contamination from its peak severity: the separated placement can yield a larger fraction of contaminated subcarriers, while the overlap-outage placement yields fewer contaminated subcarriers but a substantially higher worst-case exceedance.

\begin{figure}
    \centering
    \includegraphics[scale=0.40]{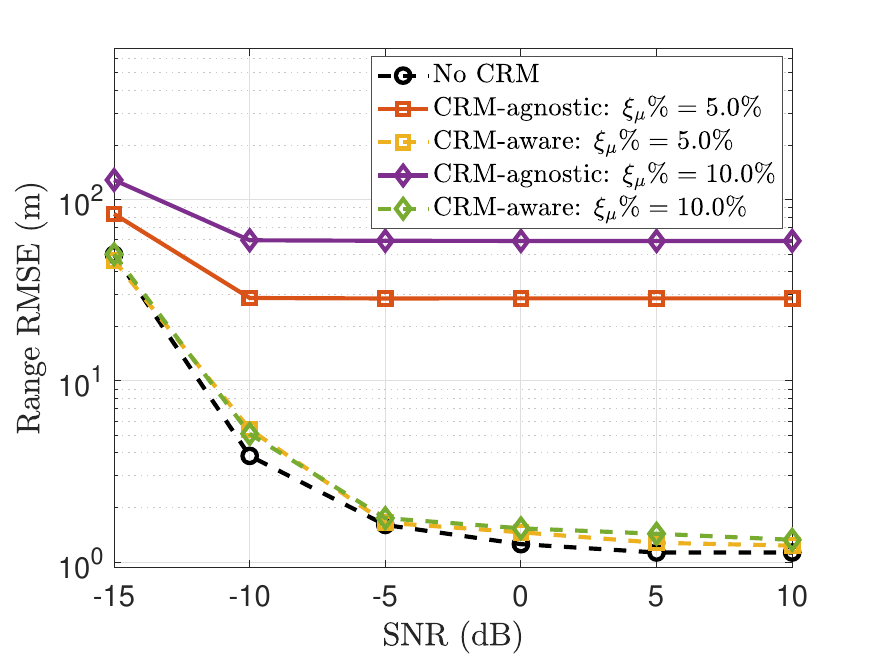} 
    \caption{Effect of chirp rate mismatch error on the range estimate.}
    \label{fig:range_rmse_chirp_Error}
\end{figure}
Fig.~\ref{fig:range_rmse_chirp_Error} shows how CRM affects range estimation for \(\mu=2\) by plotting the range RMSE against SNR for mismatch levels of $5\%$ and $10\%$, together with the case of no chirp-rate mismatch error $(\xi_\mu = 0)$. For the CRM-agnostic receiver, the range RMSE stops improving at high SNR and settles into a clear error floor. This happens because nominal-rate dechirping leaves the residual quadratic phase term in~\eqref{eq:crm_residual_phase}. That residual phase distorts the range focusing operation, smears the main peak, and shifts it away from the true delay. As a result, the estimation error becomes systematic rather than noise-limited, so increasing the SNR can no longer remove it. The effect becomes stronger as $|\xi_\mu|$ increases, which is why the $10\%$ mismatch case levels off at a higher RMSE than the $5\%$ case. In contrast, the proposed CRM-aware receiver uses the refined estimate $\hat{\mu}$ from~\eqref{eq:muhat_mu} to compensate for the mismatch before dechirping. By reducing the residual quadratic phase, it removes this systematic bias and brings the performance close to the matched case for all tested mismatch levels.
\begin{figure}
    \centering
    \includegraphics[scale=0.40]{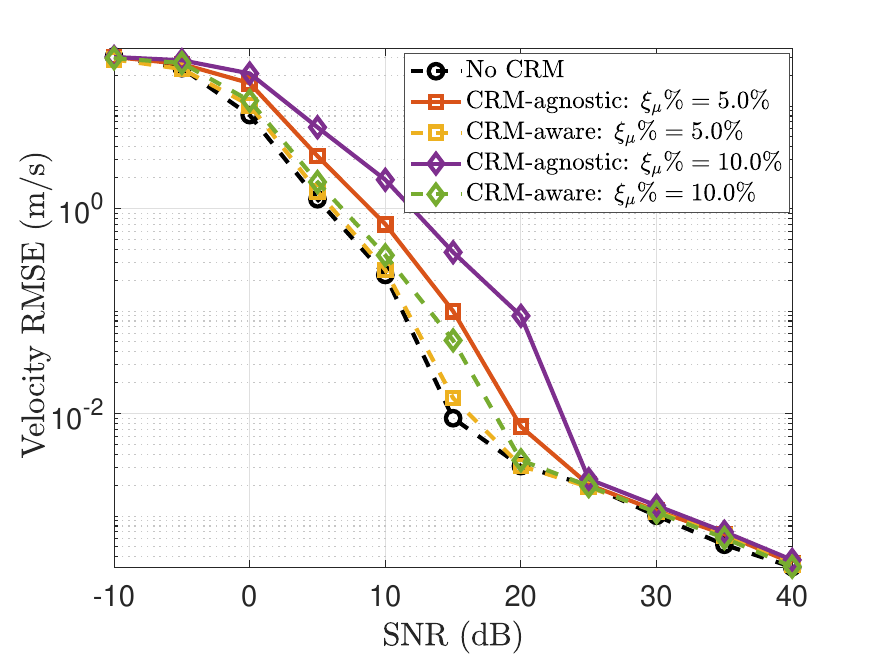} 
    \caption{Effect of chirp rate mismatch error on the velocity estimate.}
    \label{fig:vecloit_chirprate_error}
\end{figure}

Fig.~\ref{fig:vecloit_chirprate_error} shows the corresponding velocity RMSE for \(\mu=2\). In this case, the impact of CRM differs from that observed for range estimation. While CRM introduces a residual phase distortion under nominal dechirping, its effect on velocity estimation is less severe than on range estimation. In contrast to range estimation, the velocity estimate derived from the phase evolution across multiple pulses demonstrates resilience to CRM. Since CRM only fluctuates slowly, the residual quadratic phase in \eqref{eq:crm_residual_phase} is identical on every pulse. This common contribution therefore cancels in the pulse-to-pulse phase-difference operation used for Doppler estimation and introduces no bias on the velocity estimate.  Consequently the CRM-agnostic receiver does not exhibit an error-floor at high SNRs. The proposed CRM-aware receiver compensates for this mismatch and restores the velocity-estimation performance so that it closely follows the matched benchmark.
\begin{figure}
    \centering
    \includegraphics[scale=0.36]{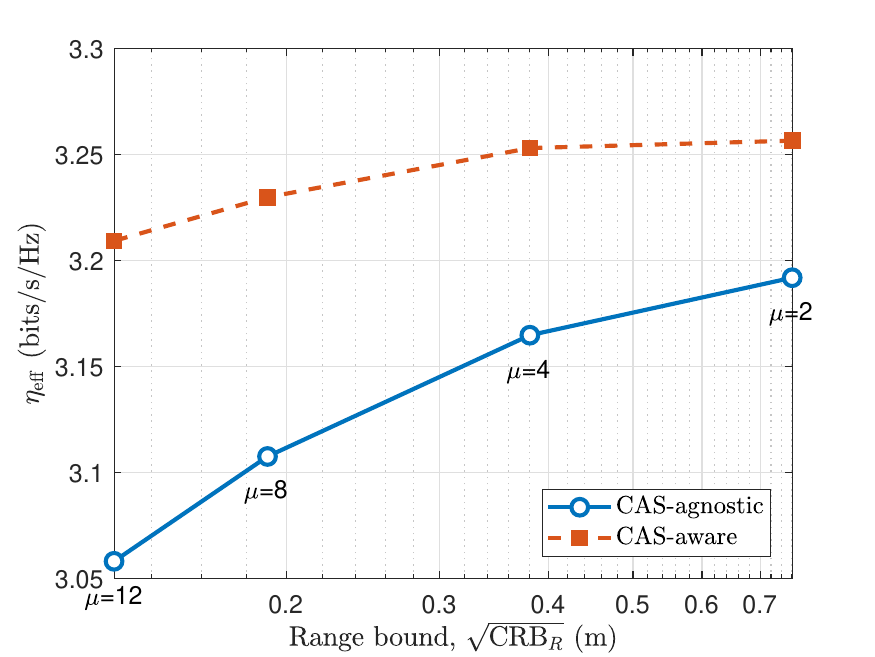} 
    \caption{Communication--sensing tradeoff between effective spectral efficiency
\(\eta_{\mathrm{eff}}\) and the CRB-based range bound
\(\sqrt{\mathrm{CRB}_{R}}\) for the CAS-agnostic and CAS-aware receivers,
sweeping the chirp-rate parameter \(\mu \in \{2,4,8,12\}\) at fixed chirp
amplitude \(A\).}
\label{fig:eta_vs_mu}
\end{figure}
\begin{figure}
    \centering
    \includegraphics[scale=0.38]{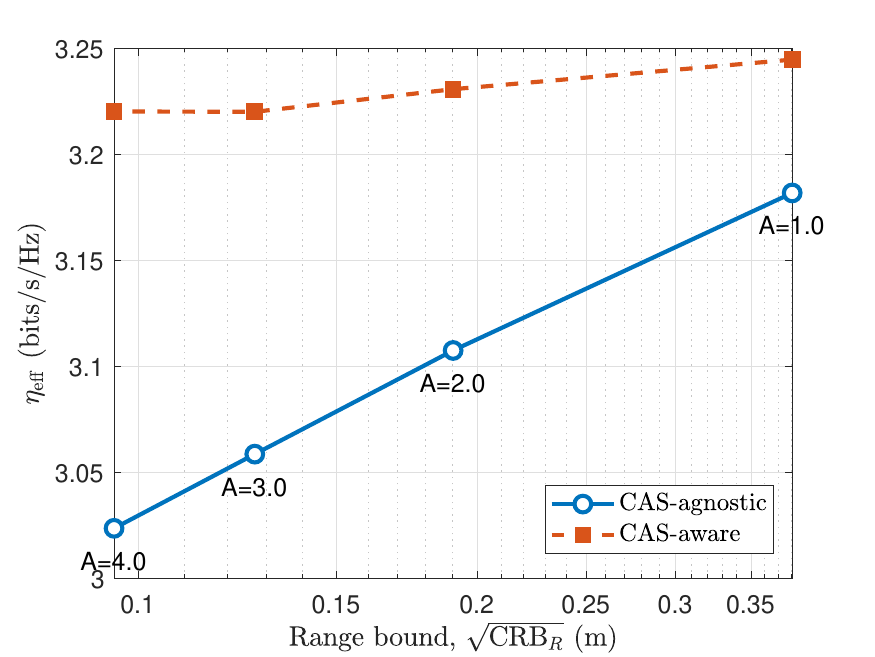} 
   \caption{Communication--sensing tradeoff between effective spectral efficiency
\(\eta_{\mathrm{eff}}\) and the CRB-based range bound
\(\sqrt{\mathrm{CRB}_{R}}\) for the CAS-agnostic and CAS-aware receivers,
sweeping the chirp amplitude \(A \in \{1,2,3,4\}\) at fixed chirp-rate
parameter \(\mu\).}
\label{fig:eta_vs_A}
\end{figure}
Fig.~\ref{fig:eta_vs_mu} and Fig.~\ref{fig:eta_vs_A} present the communication--sensing tradeoff in terms of
the effective spectral efficiency \(\eta_{\mathrm{eff}}\) and the CRB-based
range bound \(\sqrt{\mathrm{CRB}_{R}}\). In Fig.~\ref{fig:eta_vs_mu}, the chirp-rate
parameter is swept over \(\mu\in\{2,4,8,12\}\), while the chirp amplitude is
fixed at \(A=2\). Increasing \(\mu\) enlarges the effective chirp bandwidth
and improves the range bound, but it also strengthens the CAS and reduces the
effective spectral efficiency. In Fig.~\ref{fig:eta_vs_A}, the chirp amplitude is swept over
\(A\in\{1,2,3,4\}\), while the chirp-rate parameter is fixed at \(\mu=8\).
Increasing \(A\) improves the sensing bound by increasing the received
sensing SNR, while it increases the chirp-induced interference imposed on
the data subcarriers. In both sweeps, the CAS-aware receiver achieves a
higher \(\eta_{\mathrm{eff}}\) than the CAS-agnostic receiver at the same
sensing operating point, confirming that the proposed cancellation improves
the communication--sensing tradeoff.

\begin{figure}
    \centering
    \includegraphics[scale=0.38]{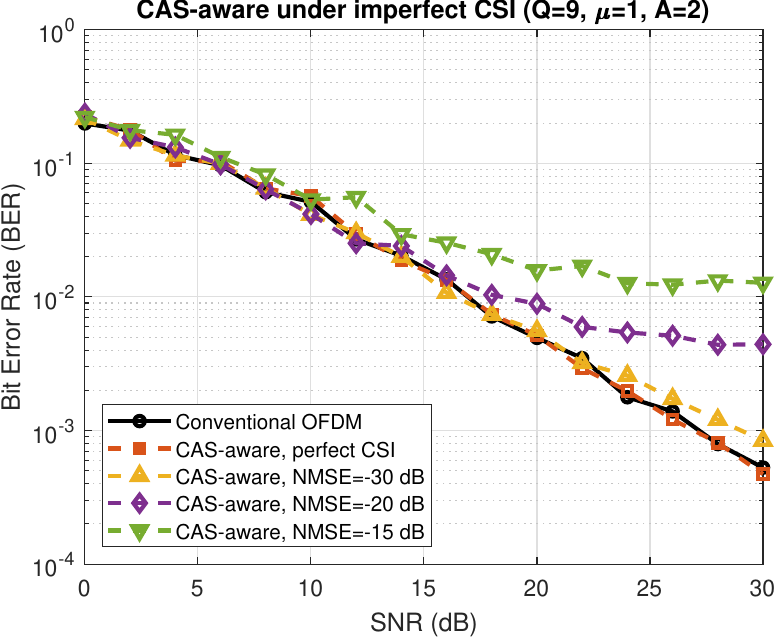} 
    \caption{BER performance of the CAS-aware receiver under imperfect CSI for
\(Q=9\), \(\mu=1\), and \(A=2\).}
\label{fig:imperfect_csi}
\end{figure}
The performance of the CAS-aware receiver depends on the accuracy of the
channel estimate used for chirp-leakage reconstruction and equalization. In
practice, \(\hat{H}[k]\) is obtained using pilot-aided channel estimation~\cite{4267831}. Following the imperfect-CSI
models in~\cite{10382158}, we formulate the estimate as
\(\hat{H}[k]=H[k]+e_H[k]\), where
\(e_H[k]\sim\mathcal{CN}(0,\sigma_e^2)\) is independent of \(H[k]\) and noise.
The error level is measured by the normalized mean-square error (NMSE),
\(\mathrm{NMSE}=\mathbb{E}\{|e_H[k]|^2\}/\mathbb{E}\{|H[k]|^2\}\). Since the
channel is normalized to \(\mathbb{E}\{|H[k]|^2\}=1\), we have
\(\sigma_e^2=10^{\mathrm{NMSE}_{\mathrm{dB}}/10}\).

Fig.~\ref{fig:imperfect_csi} evaluates the CAS-aware receiver for \(Q=9\), \(\mu=1\), and \(A=2\).
For \(\mathrm{NMSE}=-30~\mathrm{dB}\), the BER remains close to the perfect-CSI
case, while larger errors, i.e. \(\mathrm{NMSE}=-20~\mathrm{dB}\) and
\(-15~\mathrm{dB}\), produce a high-SNR error floor. This occurs because
channel-estimation errors make the reconstructed interference \(\hat{I}[k]\)
imperfect, leaving residual CAS after cancellation. Hence, the CAS-aware
receiver is robust to moderate CSI errors, but its high-SNR performance is
limited by channel-estimation accuracy.
\vspace{-0.5em}
\section {Conclusions}
\label{sec:conclusion}
The practical challenges of amalgamating chirps with an OFDM framework designed for ISAC were analyzed. We identified two distinct structural impairments: 1. CAS compromises communication integrity through spectral leakage, while 2. CRM introduces systematic biases in range estimation and signal to noise ratio penalties in velocity estimation. Through analytical modeling of the interference and the development of targeted mitigation strategies, including a CAS-aware interference cancellation receiver and a CRM-aware dechirping refinement stage, we show that the effects of these impairments can be substantially reduced. 
Future work can extend the proposed chirp--OFDM framework to broader ISAC
scenarios, including artificial-intelligence (AI)-enhanced adaptive waveform configuration, where the number of CBSs, chirp rate, chirp power, and receiver-processing mode can be selected according to sensing and communication requirements~\cite{10663823}.
\bibliographystyle{IEEEtran}
\bibliography{MyRef}
\end{document}